\documentclass[review]{elsarticle}
\usepackage[T1]{fontenc}
\usepackage{hyperref}

\usepackage{booktabs}
\usepackage{enumitem}
\usepackage{wasysym}
\usepackage{tabularx}
\usepackage{etoolbox}
\AtBeginEnvironment{tabular}{\selectfont}
\usepackage{tikz}
\usepackage{pgfplots}
\pgfplotsset{compat=1.17}
\usetikzlibrary{shapes.geometric,arrows.meta,positioning,calc,matrix,fit,backgrounds}
\definecolor{cink}{HTML}{14324F}
\definecolor{cmain}{HTML}{1D4E77}
\definecolor{cmid}{HTML}{34618C}
\definecolor{caccent}{HTML}{4F79A5}
\definecolor{csoft}{HTML}{7FA1C3}
\definecolor{cgreen}{HTML}{34618C}
\definecolor{cwarn}{HTML}{14324F}
\definecolor{cgrey}{HTML}{6E88A3}
\definecolor{clight}{HTML}{EBF1F8}
\tikzset{
  box/.style={draw=cmain,thick,rounded corners=2pt,fill=clight,align=center,inner sep=4pt,font=\small},
  boxa/.style={box,draw=caccent,fill=caccent!12},
  boxg/.style={box,draw=cmid,fill=cmid!10},
  boxw/.style={box,draw=cink,fill=cink!8},
  chip/.style={draw=cmain!70,thick,rounded corners=2pt,fill=white,align=center,inner sep=2.5pt,font=\scriptsize,minimum height=5mm},
  chipg/.style={chip,draw=cmid!80,fill=cmid!8},
  chipw/.style={chip,draw=cink!80,fill=cink!6},
  hdr/.style={font=\small\bfseries,text=cmain},
  lbl/.style={font=\footnotesize},
  ar/.style={-{Latex[length=2.2mm]},thick,draw=cmain!85},
  arc/.style={-{Latex[length=2.2mm]},thick,draw=caccent!95},
  arg/.style={-{Latex[length=2.2mm]},thick,draw=cmid!85},
  arw/.style={-{Latex[length=2.2mm]},thick,draw=cink!85},
}
\pgfplotsset{tic/.style={axis line style={cgrey},tick style={cgrey},
  ylabel style={font=\footnotesize},xlabel style={font=\footnotesize},
  ticklabel style={font=\footnotesize},legend style={font=\scriptsize,draw=cgrey!60}}}

\newcommand{\PSr}[1]{[P#1]}
\newcommand{\PSg}[1]{[#1]}
\newcommand{\cfull}{{\color{cmain}\CIRCLE}}
\newcommand{\chalf}{{\color{cmain}\LEFTcircle}}
\newcommand{\cnone}{{\color{cmain}\Circle}}
\newcommand{\answer}[2]{\medskip\noindent\colorbox{clight}{\parbox{\dimexpr\linewidth-2\fboxsep\relax}{\small\textbf{Answer to #1.}~#2}}\medskip}
\newcommand{\bd}[1]{\textsf{BD#1}}
\newcommand{\mech}[1]{\textsf{M#1}}

\journal{Journal of Systems and Software}

\begin{document}

\begin{frontmatter}
\title{Talking in Code: A Systematic Review of Human--LLM Conversation in Writing and Reviewing Code}

\author[a]{Mahyar T. Moghaddam\corref{cor1}\fnref{orcid1}}
\ead{mtmo@mmmi.sdu.dk}\fnref{arxiv}
\author[a]{Torben Worm\fnref{orcid2}}
\ead{tow@mmmi.sdu.dk}
\cortext[cor1]{Corresponding author.}
\fntext[orcid1]{ORCID: 0000-0001-5028-7546}
\fntext[orcid2]{ORCID: 0000-0002-4386-5683}
\affiliation[a]{organization={The Maersk Mc-Kinney Moller Institute, University of Southern Denmark},
            addressline={Campusvej 55},
            postcode={5230},
            city={Odense M},
            country={Denmark}}
\fntext[arxiv]{This paper is under review in a journal. At the moment, the readers will need to cite using arXiv DOI. After journal publication, we encourage the readers to read and cite the updated version.}

\begin{abstract}
Natural language conversation has become a working interface to source code: developers now instruct, steer, and correct large language models in chat panels, editors, pull requests, and agent consoles. We systematically reviewed studies of how developers and large language models communicate when writing and reviewing code. From 3{,}526 unique records retrieved across four digital libraries, complemented by backward and forward snowballing, we select and analyse 181 peer-reviewed primary studies published between 2022 and mid-2026. Each is coded against sixty extraction fields. The synthesis contributes four reusable structures. T1 is an anatomy of developer-model dialogue that reconciles the units, structures, and move vocabularies used across the field. T2 is a taxonomy of fifteen conversational breakdowns in four macro-failures: intent formation, interpretation, common ground, and control and trust. T3 catalogues thirteen mechanism classes by their moment of intervention in the conversational loop. T4 is an evidence profile that grades every claim by how realistic the interaction was and which turn regime was evaluated. The coverage map shows which mechanism classes and breakdowns appear in the same studies. Few studies combine a proposed mechanism with an account of sycophancy, verification burden, or fluent responses that conceal misunderstanding. Standalone chat interfaces account for 62\% of studies. We integrate the four structures into the Common Ground Framework, a reference model with defined procedures for diagnosing conversational tooling, positioning new studies, and auditing evaluations. We derive from the empty regions of the coverage map a ten-item research roadmap for conversation-aware software engineering.

\end{abstract}

\begin{keyword}
conversational software engineering \sep large language models \sep human--AI interaction \sep code review \sep code generation \sep multi-turn dialogue \sep systematic literature review
\end{keyword}
\end{frontmatter}


\section{Introduction}\label{sec:intro}

Every generation of computing has renegotiated the boundary between human intention and machine execution. Assembly gave way to compilers, compilers to interactive environments, and interactive environments to frameworks that absorb ever larger portions of routine construction~\cite{brooks1987}. The current renegotiation is of a different kind. With large language models (LLMs)~\cite{brown2020,chen2021codex}, the negotiation itself has become linguistic. A developer states an intention in natural language, a model proposes an implementation, and the two parties converge on working software through an exchange of utterances, artifacts, and corrections. If this trajectory continues, conversation will not be an accessory to programming environments but a durable layer of the programming stack~\cite{bommasani2021}. It will sit between intention and implementation the way high-level languages once came to sit between design and machine code. Understanding how that layer behaves, where it fails, and how it can be engineered is therefore core software engineering work, no longer a usability sidebar.

The practice is already ubiquitous~\cite{ziegler2024}. Developers converse with assistants in standalone chat windows, in editor-integrated panels that see the open file, and in pull-request threads where model output is reviewed alongside human contributions. They converse in command-line and voice interfaces too, and increasingly through agents that plan and execute multi-step changes while reporting back for approval. Conversation is where requirements are articulated and misarticulated, where the model's interpretation is accepted or contested, where trust is calibrated turn by turn, and where verification costs land. In code review, the same dynamics appear in a different key. Review comments are terse, indirect natural language whose interpretation by models, and whose generation for human consumption, is itself a conversational problem.

Yet across the research literature the conversation is everywhere the instrument and only rarely the object. Studies evaluate what assistants can produce, how productive their users become, and how developers feel about them. The dialogic machinery that produces those outcomes (turns, repairs, clarifications, grounding, initiative) remains under-examined and scattered across communities that seldom cite one another. Five gaps motivate this review. First, there is no shared anatomy: studies operationalise ``a conversation'' at units ranging from a single prompt revision to a five-day working relationship. The term multi-turn covers at least five distinct interaction regimes whose results are not comparable. Second, knowledge about conversational failure is fragmented: underspecified intent, silent misinterpretation, context loss, absent clarification, and misplaced trust are documented repeatedly but never assembled into a common failure model. Third, the mechanisms proposed against these failures (clarification generation, grounding artifacts, steering controls, proactive initiative, verification support) have never been catalogued or linked to the failures they claim to address. Fourth, the evidence itself has not been profiled: much of the field evaluates multi-turn claims with simulated users and fixed feedback rounds whose fidelity to human interaction is almost never validated. Fifth, the production literature and the review literature study the same communicative phenomena in mutual isolation.

This article closes those gaps with a systematic literature review, with the unit of analysis being the conversation and the scope spanning writing and reviewing code. Following established guidelines for systematic reviews and mapping studies~\cite{kitchenham2007,petersen2015,prisma2021}, we searched IEEE Xplore, Scopus, Web of Science, and the ACM Digital Library, retrieving 4{,}641 records that reduced to 3{,}526 after deduplication. Title and abstract screening retained 251 records. Full-text assessment against explicit criteria retained 172. One iteration of backward and forward snowballing~\cite{wohlin2014} added nine studies, each traceable to the primary study through which it was reached. The final corpus comprises 181 peer-reviewed primary studies, published between 2022 and mid-2026. Each is coded against sixty extraction fields covering bibliographics, study design, conversational structure, breakdowns, mechanisms, evaluation practice, and theoretical grounding. The complete decision log, codebook, and coded dataset ship as a replication package \footnote{\url{https://figshare.com/s/e35b2f078cbdf7fa9a00}}.

The synthesis yields findings that change how the area should see itself. The field is young and steep: a single study in 2022 grows to 69 in 2024 and 40 in the first half of 2026. It is also lopsided in informative ways. Standalone chat interfaces account for 62\% of interaction loci even as practice moves into IDEs and agentic tooling. 
The review side contributes only 20 of 181 studies, and reference-level citation analysis shows the two sides barely read each other. Nine of 150 production-side studies cite anything from the review side, and only three of those reach a purely review-side primary rather than a boundary corpus. 
Evaluation practice concentrates in a benchmark corner of simulated users and fixed feedback rounds: it evaluates fixed, simulated exchanges while most tools target open-ended working sessions. Only one study in the corpus validates its simulated users against human behaviour. Theoretical machinery purpose-built for these questions (grounding, conversation analysis, mixed-initiative interaction) is engaged as an analytic frame by 23 studies and absent from 135. Where the field has committed effort, it has produced results: steering and decomposition, dialogue-aware retrieval, conversational memory, and proactivity are maturing mechanism classes with converging design knowledge. Thirteen studies already report real deployments.

This article makes the following contributions:
\begin{enumerate}
\item \textbf{T1, an anatomy of developer--LLM conversation} that reconciles the units of analysis, structural dimensions, and recurrent human moves used across 181 studies (Section~\ref{sec:rq2}), including a disambiguation of five incompatible senses of ``multi-turn interaction''.
\item \textbf{T2, a breakdown taxonomy}: fifteen conversational failures, grounded in the studies that evidence them and organised into four macro-failures of intent formation, interpretation, common ground, and control and trust (Section~\ref{sec:rq3}).
\item \textbf{T3, a mechanism catalogue}: thirteen classes of countermeasure placed at their moment of intervention in the conversational loop, with the design knowledge each class has accumulated (Section~\ref{sec:rq4}).
\item \textbf{A coverage map} crossing T2 with T3 that identifies which documented failures current mechanisms address and which, including sycophancy, verification burden, constraint conflict, and fluent masking, they do not (Figure~\ref{fig:matrix}).
\item \textbf{T4, an evidence profile} grading the corpus by interaction realism, evaluated turn regime, and interlocutor authenticity, which localises the field's evaluation debt (Section~\ref{sec:rq5}).
\item \textbf{The Common Ground Framework}, a reference model integrating T1 through T4 with explicit procedures for diagnosing conversational tooling, positioning new studies, and auditing evaluation designs (Section~\ref{sec:framework}).
\item \textbf{A research roadmap} of ten directions derived from the gaps the coverage map exposes and the evidence profile, together with the full replication package (Section~\ref{sec:discussion}).
\end{enumerate}

The remainder of the article is organised as follows. Section~\ref{sec:background} supplies the dialogue-theoretic vocabulary the synthesis relies on, situates the review against its predecessor secondary studies, and draws the boundary between completion-based and conversational interaction. Section~\ref{sec:methodology} details the protocol. Sections~\ref{sec:rq1} through~\ref{sec:rq5} answer the five research questions. Section~\ref{sec:framework} presents the framework, Section~\ref{sec:discussion} develops implications and the roadmap, Section~\ref{sec:threats} examines threats to validity, and Section~\ref{sec:conclusion} concludes.

\section{Background and Related Secondary Studies}\label{sec:background}

The synthesis in this article repeatedly reaches for concepts that were developed, in some cases half a century ago, to explain how human conversation works. This section introduces that vocabulary for readers from software engineering who may not have encountered it (Section~\ref{sec:background:theory}). It then traces how conversational interaction with code evolved before and after LLMs (Section~\ref{sec:background:evolution}) and positions this review against the secondary studies nearest to it (Section~\ref{sec:background:related}).

\subsection{Conversation as an Object of Theory}\label{sec:background:theory}

\textbf{Grounding and common ground.} Clark and colleagues model conversation as a coordination problem. Participants accumulate \emph{common ground}, the set of mutual beliefs each can assume the other holds. Every contribution must be \emph{grounded}, that is, evidenced as understood, before the conversation can safely build on it~\cite{clark1991,clark1996}. Grounding is not free. Interlocutors follow a principle of least collaborative effort, investing in acknowledgements, restatements, and clarifying questions only as much as the task's tolerance for error demands. Programming is an extreme case: the tolerance for error is near zero, yet a developer and a model share almost no background, so the common ground must be built explicitly. It is built in the prompt, in retrieved context, or in artifacts such as tests and plans. Much of what Section~\ref{sec:rq3} classifies as breakdown is, in this vocabulary, grounding that was skipped, and much of what Section~\ref{sec:rq4} catalogues as mechanism is grounding given a user interface.

\textbf{Turn-taking, adjacency, and repair.} Conversation analysis describes the machinery of talk. Turns are allocated by a turn-taking system~\cite{sacks1974}. Utterances come in \emph{adjacency pairs} such as question and answer, where the first part makes the second conditionally relevant. Misunderstandings are handled by \emph{repair}, and repair has a documented preference structure: the speaker of a trouble source corrects it (self-repair) more readily than the other party does (other-initiated repair)~\cite{schegloff1977}. These constructs transfer directly: a developer's correction of a wrong implementation is other-initiated repair. A model that asks before acting converts a would-be repair into an insertion sequence before the trouble occurs. The observation, recurring throughout the corpus, that assistants answer rather than ask is a statement about which party performs repair and when.

\textbf{Speech acts and implicature.} Utterances do things: they instruct, commit, request, and assert~\cite{austin1962}. Grice's cooperative principle explains how hearers enrich what is said into what is meant~\cite{grice1975}, an enrichment that fails instructively when one party is a model. Review comments such as ``why not use a map here?'' are requests for change wearing the syntax of a question. Their machine interpretation is a running theme of the review-side studies in this corpus.

\textbf{Initiative and mixed-initiative interaction.} Horvitz's principles frame when a system should act, ask, or wait, weighing the expected value of intervention against the cost of interruption~\cite{horvitz1999}. The recent turn toward proactive programming assistants is an empirical test bed for exactly this calculus.

\textbf{Trust, reliance, and automation.} Decades of human factors research show that trust in automation is calibrated by experience and miscalibrated by fluency, with the twin failure modes of overreliance and disuse~\cite{lee2004,parasuraman1997}. Conversational fluency is a trust cue that code correctness does not warrant, which is why calibration failures occupy an entire cluster of the breakdown taxonomy. General guidance for human-AI interaction~\cite{amershi2019} and dialogue-system engineering, including information-state approaches to dialogue management~\cite{traum2003,jurafsky2023}, complete the toolkit.

\subsection{From Chatbots and Completion to Conversation}\label{sec:background:evolution}

Conversational interaction with development tooling predates LLMs: a decade of software engineering chatbots automated bug triage, build queries, and task management over intent-classification pipelines. ``Conversational programmers'', people who learn programming concepts to converse credibly with engineers rather than to write code, were studied as a population as early as 2016~\cite{chi2016conv}. What LLMs changed is the direction of accommodation: earlier systems required humans to phrase requests the machine could parse, whereas current models accept the developer's own language and sustain an exchange about it. This review draws its technology boundary there, including pre-LLM work only where the conversation itself was the object of study through simulated interlocutors.

A second boundary separates conversation from completion. Inline code completion, exemplified by the original GitHub Copilot interaction model, was shown by Barke et al.\ to split into acceleration and exploration modes. In both modes the developer communicates through code context and accepts or rejects proposals~\cite{barke2023grounded}. There is interaction here, but no natural-language exchange: no utterances, no repair, no clarification. This review therefore includes completion studies only when they add a dialogic channel, and treats the completion literature as an adjacent, already well-surveyed body of work.

\subsection{Related Secondary Studies}\label{sec:background:related}

Several secondary studies border this one. None takes the conversation as its unit of analysis across both production and review. Table~\ref{tab:surveys} makes the comparison explicit. Hou et al.'s systematic review of LLMs for software engineering organises the field by task and technique, treating interaction as an application detail~\cite{hou2024}. Sergeyuk et al.\ review human-AI experience in the IDE, whose scope is the interface surface rather than the dialogue conducted through it. Its boundary excludes the pull-request and standalone-chat loci where most conversational evidence lives~\cite{sergeyuk2025}. Sapkota et al.\ contrast vibe coding with agentic coding as paradigms, a conceptual mapping of autonomy levels that stops short of a systematic synthesis of interaction evidence~\cite{sapkota2025}. Surveys of dialogue systems in NLP cover the machinery of conversation without software artifacts or developer populations~\cite{gu2022}. The remaining adjacent bodies, prompt engineering guidance and completion-interaction studies, address single utterances and non-linguistic interaction respectively. No existing secondary study occupies this position: the conversation as the object, spanning code production and code review, synthesised into failure and mechanism taxonomies with an evidence profile.

\begin{table}[!htbp]
\caption{Positioning against the nearest secondary studies. SR = systematic, protocol-driven method; CU = the conversation as unit of analysis; SE = software artifacts and developer populations first-class; BS = both code production and code review in scope; HE = human interaction evidence synthesised; RP = complete public replication package. \cfull~= full, \chalf~= partial, \cnone~= absent.}
\label{tab:surveys}
\small
\begin{tabular}{@{}p{6.3cm}cccccc@{}}
\toprule
\textbf{Secondary study} & \textbf{SR} & \textbf{CU} & \textbf{SE} & \textbf{BS} & \textbf{HE} & \textbf{RP}\\
\midrule
Hou et al.\ 2024, LLMs for SE~\cite{hou2024} & \cfull & \cnone & \cfull & \chalf & \cnone & \chalf\\
Sergeyuk et al.\ 2026, human-AI experience in the IDE~\cite{sergeyuk2025} & \cfull & \chalf & \cfull & \cnone & \cfull & \chalf\\
Sapkota et al.\ 2025, vibe versus agentic coding~\cite{sapkota2025} & \cnone & \chalf & \cfull & \cnone & \cnone & \cnone\\
Ni et al.\ 2023, dialogue systems~\cite{gu2022} & \cnone & \cfull & \cnone & \cnone & \chalf & \cnone\\
\textbf{This review} & \cfull & \cfull & \cfull & \cfull & \cfull & \cfull\\
\bottomrule
\end{tabular}
\end{table}

\section{Methodology}\label{sec:methodology}

The review follows the guidelines of Kitchenham and Charters for systematic literature reviews~\cite{kitchenham2007} and incorporates mapping-study practice for classification-oriented questions~\cite{petersen2015}. It applies snowballing per Wohlin~\cite{wohlin2014} and reports selection per PRISMA~2020 and its search extension~\cite{prisma2021,prismas2021}. A replication package accompanies the article, containing the complete per-record decisions, the codebook, the coded dataset, and all figure data.

\subsection{Goal and Research Questions}\label{sec:method:rqs}

The goal is to characterise, structure, and appraise the research on natural-language conversation between humans and LLM-based systems in the writing and reviewing of code. The conversation itself is the unit of analysis. Five research questions operationalise this goal:

\begin{description}
\item[RQ1 (Landscape).] What is the shape of the research field: its growth, communities, venues, study types, populations, interaction loci, maturity, and theoretical grounding?
\item[RQ2 (Anatomy).] How is developer-model conversation structured: what units, structures, moves, initiative patterns, and context-handling postures do studies observe or design?
\item[RQ3 (Breakdowns).] What conversational failures are documented, what causes and consequences are attributed to them, and how do they manifest on the production and review sides?
\item[RQ4 (Mechanisms).] What mechanisms have been proposed or evaluated against those failures, what design knowledge has each accumulated, and which documented failures remain unaddressed?
\item[RQ5 (Evidence).] How is conversational interaction evaluated: at what realism, under which turn regimes, against which interlocutors and measures, and with what methodological rigour?
\end{description}

\subsection{Search Strategy}\label{sec:method:search}

\textbf{Sources and date.} The automated search covered IEEE Xplore, Scopus, Web of Science, and the ACM Digital Library, with no lower publication bound and coverage through the search date (at the end of June and early July 2026). The four libraries jointly index the software engineering, HCI, and systems venues where this literature concentrates. NLP venues are reached through Scopus and Web of Science indexing and through snowballing.

\textbf{Master string.} The string intersects three concept groups: conversational interaction (C1), code and software engineering (C2), and large language models (C3). Group C1 deliberately excludes the bare wildcard \texttt{chat*} and the term \texttt{interactiv*}: calibration showed both flood results with chatbot-application and interactive-system work outside scope. The recall they would contribute is recovered through snowballing, a design decision whose consequences Section~\ref{sec:threats} quantifies. The executed string is:

\medskip
\noindent\colorbox{clight}{\parbox{\dimexpr\linewidth-2\fboxsep\relax}{\ttfamily\footnotesize
( conversation* OR dialog* OR "multi-turn" OR multiturn OR chatbot OR "chat-based" OR "chat interface" OR "pair programming" OR "turn-taking" )\\
AND ( "code generation" OR "program synthesis" OR "code completion" OR "code refinement" OR "program repair" OR debugging OR programming OR "software development" OR "software engineering" OR "code understanding" OR "program comprehension" OR "code review" OR "pull request" OR "merge request" OR "review comment" OR Gerrit )\\
AND ( "large language model" OR LLM OR ChatGPT OR GPT OR Copilot OR Codex OR "generative AI" OR "foundation model" OR "AI assistant" OR "coding assistant" OR "programming assistant" )}}
\medskip

\textbf{Per-database adaptation.} Each library imposes its own field syntax and limits. The exact adapted queries are reproduced in the replication package. Titles, abstracts, and keywords were searched in Scopus (1{,}430 records), Web of Science (907), and IEEE Xplore (1{,}920). The ACM Digital Library was queried on metadata scope (384 records).

\textbf{Pre-registered contingency families and grey layer.} Because terminology in this area is unstable, the search protocol pre-registered three supplementary vocabulary families as contingency recall nets alongside the master string. Family A collects exact paradigm names such as conversational programming and AI pair programming. Family B pairs interaction-phenomenon terms (clarification, ambiguity, underspecification, grounding) with code and model terms. Family C pairs review-discourse terms (review comments, pull-request discussion, pragmatics) with model terms. The protocol's rule was to execute a family only if the recall check below showed the master string missing seeds in that family's territory. The check did not trigger them: the executed master string retrieved every database-indexed seed, including the review-pragmatics seeds Family C was designed to protect. The families remain documented but unexecuted contingencies, with their verbatim strings in the replication package. A grey-literature layer admitted arXiv-hosted work reached through snowballing under an evidence-tier marking. Recall was assessed against a pre-defined twelve-seed quasi-gold set: a seed counted as reached if it appeared in the executed search results, in the records assessed at the criteria stage, or in the grey layer (see the package and Section~\ref{sec:threats}).

\subsection{Selection}\label{sec:method:selection}

\textbf{Deduplication.} 
The four databases yielded 4,641 records. Grouping records by normalised title yielded 3,526 groups, of which 813 appeared in more than one database. Screening totals below refer to these groups. The replication workbook retains the codes recorded for each database copy.


\textbf{Screening.} Titles and abstracts were screened against the criteria of Tables~\ref{tab:ic} and~\ref{tab:ec}. Exclusion codes were applied in a fixed order (EC2, EC3, EC1, EC5, EC8, then the remainder) so that every exclusion carries its first failing criterion. 3{,}275 records were excluded and 251 retained, of which 95 were marked borderline and carried forward for full-text adjudication rather than resolved from the abstract.

\begin{table}[!htbp]
\caption{Inclusion criteria. A study enters the corpus only if all six hold.}
\label{tab:ic}
\small
\begin{tabular}{@{}p{1.15cm}p{2.9cm}p{7.0cm}@{}}
\toprule
\textbf{ID} & \textbf{Title} & \textbf{Criterion}\\
\midrule
\textbf{IC1} & Subject & Conversational or multi-turn natural-language interaction between a human and an LLM-based system around code artifacts, or LLM interpretation of human-authored conversational artifacts (review comments, pull-request and merge-request threads, developer utterances).\\
\textbf{IC2} & Contribution & A technique, system, benchmark or dataset, corpus, or human study in which the conversational dimension is an explicit object of study or design element.\\
\textbf{IC3} & Scope & A human party participates, the communicative artifact is human-authored, or the interlocutor is explicitly simulated and the simulated dialogue is itself the object of study.\\
\textbf{IC4} & Type & Primary study, peer reviewed. A preprint reached through snowballing could enter provisionally, pending publication.\\
\textbf{IC5} & Language & Written in English.\\
\textbf{IC6} & Accessibility & Full text available.\\
\bottomrule
\end{tabular}
\end{table}

\begin{table}[!htbp]
\caption{Exclusion criteria, applied in the fixed order EC2, EC3, EC1, EC5, EC8, remainder. Each excluded record carries its first failing criterion.}
\label{tab:ec}
\small
\begin{tabular}{@{}p{1.15cm}p{2.9cm}p{7.0cm}@{}}
\toprule
\textbf{ID} & \textbf{Title} & \textbf{Criterion}\\
\midrule
\textbf{EC1} & No conversational object & Single-shot generation, completion, or repair; GUI-only or completion-only interaction; agent pipelines with no human party, no human-authored communicative artifact, and no simulated dialogue under IC3; studies in which the conversation is the setting rather than the object; and systems that are not LLM-based, outside the simulated-interlocutor provision of IC3.\\
\textbf{EC2} & No code context & No code or software engineering context (conversational agents in other domains).\\
\textbf{EC3} & Pedagogy-primary & Tutoring, learning outcomes, or student assessment, without transferable findings on dialogue phenomena.\\
\textbf{EC4} & Off-sense terminology & The programming-literacy sense of conversational programmer (human to human).\\
\textbf{EC5} & Not a primary study & Secondary studies, editorials, posters, and front matter.\\
\textbf{EC6} & Non-English & Not written in English.\\
\textbf{EC7} & Inaccessible & Full text not accessible.\\
\textbf{EC8} & Export artifact & Aggregate index or export-artifact record.\\
\bottomrule
\end{tabular}
\end{table}

\textbf{Full-text eligibility.} All 251 screened-in records were assessed on full text. 172 were retained and 79 excluded (EC5: 35, EC1: 33, EC3: 6, EC2: 3, EC8: 1, EC7: 1), with a written reason per exclusion. Every long paper excluded as not primary was re-read a second time before the exclusion stood.

\begin{figure}[t]\centering
\includegraphics[width=.8\linewidth]{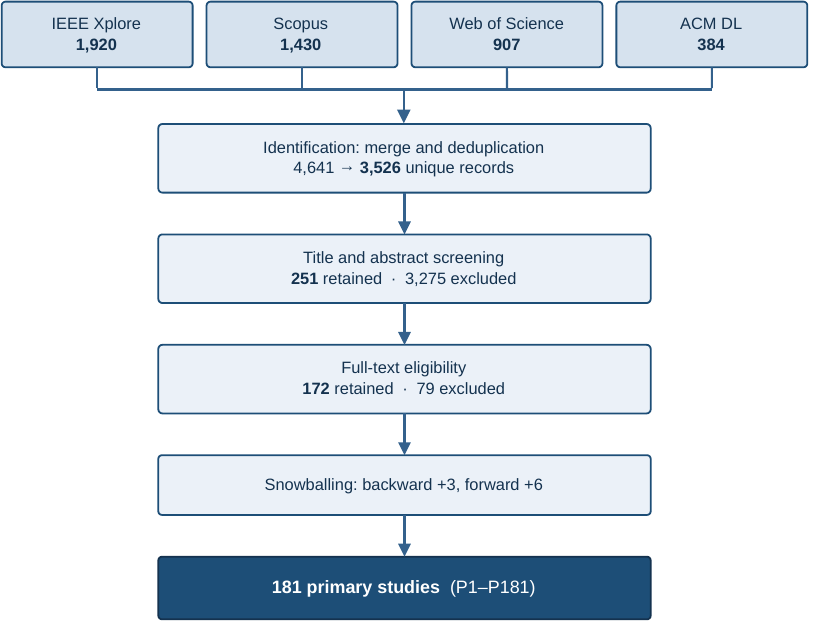}
\caption{Study identification and selection. Counts after the merge are unique
records.}
\label{fig:prisma}
\end{figure}

\textbf{Snowballing.} One backward and one forward iteration expanded the corpus~\cite{wohlin2014}. Backward: reference lists of all 172 studies were parsed (6{,}009 distinct cited titles), matched against the already-screened set, filtered for topical relevance, and assessed against the criteria, adding three studies. Forward: works citing the primary studies were inspected, deduplicated, and assessed identically, adding six. Each addition is recorded with the primary study through which it was reached. The final corpus comprises 181 primary studies, labelled P1 through P181 and listed in the replication package. One study entered as an arXiv preprint through forward snowballing and was accepted at ASE 2026 before submission \PSr{177}, so every study in the final corpus is peer reviewed. Figure~\ref{fig:prisma} summarises the flow.

\subsection{Extraction, Appraisal, and Synthesis}\label{sec:method:extraction}

Data were extracted into a structured form of sixty fields in seven blocks, each field bound to the research question it serves. A closed codebook defines every categorical value and its inclusion rule, and the full form and codebook ship with the replication package. Three fields carry particular analytic weight. 
Every extracted mechanism must be linked to the breakdown codes it targets. That linkage, not a separate judgement, produces the coverage map of Figure~\ref{fig:matrix}. 
A theoretical-grounding field records whether a study invokes conversation-analytic, grounding, mixed-initiative, speech-act, or theory-of-mind constructs as an analytic frame, as a passing mention, or not at all. That field turns the claim that the literature is atheoretical into something measured. A cross-side field, operationalised at reference level, records whether a study cites the other side of the production-review divide.

Two appraisal dimensions qualify every synthesis claim. An interaction-realism tier captures how close each study's evidence sits to real conversation. R1, no observed interaction, covers conceptual work, surveys, and static evaluation. R2, simulated interaction, covers simulated users and replayed logs. R3 is real participants in controlled settings, and R4 is real-world usage observed in the field or mined in the wild. Three rigour flags record baselines, ablations, and artifact availability.

Synthesis proceeded in two passes. A deductive pass seeded categories from the dialogue-theoretic constructs of Section~\ref{sec:background:theory} and from benchmark-design dimensions. An inductive pass open-coded phenomena and mechanisms from the extracted descriptions~\cite{saldana2021} and merged them into the families reported as T1 through T4. Whenever a family definition changed, all previously coded studies were re-checked against the revised definition. Crossing T2 with T3 yields the coverage map. Contrasting the production and review sides on every dimension of T1 and T2 supplies the unification analysis of Section~\ref{sec:rq3}.

\subsection{Conduct and Reliability}\label{sec:method:reliability}

Selection and extraction were conducted by the two authors under a consensus protocol. 
The two authors independently screened the titles and abstracts of 96 records drawn from the merged pool. For the binary screening decision, we grouped ADVANCE and INCLUDE as retention for full-text review and treated EXCLUDE as exclusion. Before reconciliation, the authors agreed on 94 of 96 records (97.92\%, Cohen’s $\kappa = 0.739$) corresponding to substantial agreement~\cite{landis1977}. They agreed to retain three records and exclude 91, and disagreed on two. The authors then discussed the disagreements and clarified the screening criteria. 
The criteria in Tables~\ref{tab:ic} and~\ref{tab:ec} are the post-calibration versions. Screening was then divided among the authors under the ordered exclusion protocol. Every record an author marked as uncertain, 95 in all, was carried to full text and adjudicated jointly. Full-text eligibility decisions were reviewed in regular consensus sessions of both authors. Three audits were run as team reviews. Every long paper excluded as not primary was re-opened. Every EC1 exclusion was re-scanned for overlooked human-participant evidence, and related rulings were checked for consistency.
Extraction paired a lead extractor per study with second-author audits of the judgement-heavy fields. The judgement-heavy fields require verbatim evidence snippets and page locators, which supported the audits. Every taxonomy definition in T1 through T4 was created or revised only in plenary session, with the re-check rule of Section~\ref{sec:method:extraction} applied to all previously coded studies after each change. Disagreements at every stage were resolved to a consensus. Section  ~\ref{sec:threats} discusses the limitations.

\section{RQ1: The Shape of the Field}\label{sec:rq1}

\subsection{Growth and Communities}\label{sec:rq1:growth}

\begin{figure}[t]\centering
\includegraphics[width=\linewidth]{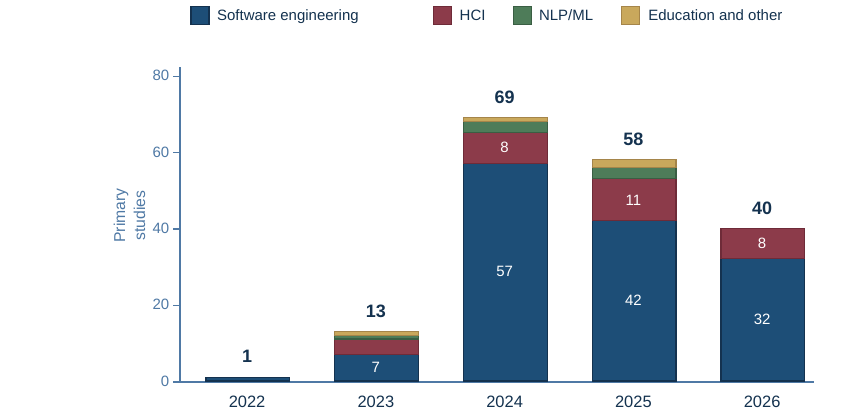}
\caption{Growth and community composition of the corpus. Software engineering
venues dominate throughout; the HCI share grows from 2024 onward, and the
NLP/ML contribution remains small in absolute terms. 2026 covers publications
indexed through the mid-2026 search date; years are issue years, except one journal article with a 2027 issue date that was online in July 2026 and is counted in 2026.}
\label{fig:growth}
\end{figure}

The field is young, steep, and unevenly distributed across research communities. One primary study predates 2023. Then come 13 in 2023, 69 in 2024, 58 in 2025, and 40 in the first half of 2026 (Figure~\ref{fig:growth}). Nothing in this trajectory suggests a plateau: the partial final year is on pace to match 2024, and the newest labels, vibe coding above all, generate their own sub-literatures within months \PSg{P80, P159, P160}. Two consequences follow for any synthesis. First, a state-of-the-art snapshot of tools or models would date before publication. The durable contribution of a review must be conceptual organisation, which is how this article is built. Second, most of the corpus is too recent to have accumulated citations, so influence measures say little, and forward snowballing over the newest work returns almost nothing. Coverage of the frontier rests on the search design rather than on citation networks.

By venue community, software engineering dominates with 139 of 181 studies, followed by human-computer interaction with 31, natural language processing with 7, education venues with 3, and one information-systems outlet. The imbalance matters because the communities bring different instruments. Nearly all of the corpus's confidential interaction experiments, its proactivity probes, and its explicit imports of interaction theory sit in the HCI minority \PSg{P92, P104, P113, P141, P147, P176, P178, P179, P181}. The SE majority contributes the mining studies, industrial cases, and benchmarks. The NLP presence is thinner than the phenomenon warrants: the community that owns dialogue modelling contributes chiefly multi-turn benchmarks and simulated-feedback methods \PSg{P39, P43, P94, P119, P132, P163}. The balance is also shifting: HCI grows from 4 studies in 2023 to 11 in 2025 and 8 in the 2026 partial year. The deepening tracks the field's questions as they turn from capability to interaction.

\subsection{Venues and the Mining-First Profile}\label{sec:rq1:venues}

Table~\ref{tab:venues} lists the venue families with three or more studies. MSR leads with 18, ahead of ICSE with 13 and CHI with 9. A mining venue leading a field about interaction is diagnostic: the cheapest evidence about conversations is logs of conversations, and the DevGPT dataset alone seeded a small industry of corpus analyses \PSg{P17, P24, P30, P52, P57, P70, P111, P125}. The profile has a cost that Section~\ref{sec:rq5} quantifies: log corpora describe what conversations look like but cannot manipulate anything, so causal design knowledge accumulates more slowly than descriptive knowledge. The journal presence (TSE, EMSE, TOSEM) is modest, as expected in a field this young. 101 studies scatter across venues contributing one or two studies each, a long tail typical of an area still choosing its homes.

\begin{table}[!htbp]
\caption{Venue families with at least three primary studies.}
\label{tab:venues}
\small
\begin{tabular}{@{}lc@{\hspace{9mm}}lc@{}}
\toprule
\textbf{Venue family} & \textbf{Studies} & \textbf{Venue family} & \textbf{Studies}\\
\midrule
MSR & 18 & TSE & 4\\
ICSE & 13 & IUI & 4\\
CHI & 9 & VL/HCC & 4\\
ASE & 7 & ICLR & 3\\
EMSE & 6 & UIST & 3\\
 & & PACM HCI, ICSME, FSE & 3 each\\
\bottomrule
\end{tabular}
\end{table}

\subsection{What Kind of Studies, About Whom, and Where}\label{sec:rq1:kinds}

\begin{figure}[t]\centering
\includegraphics[width=\linewidth]{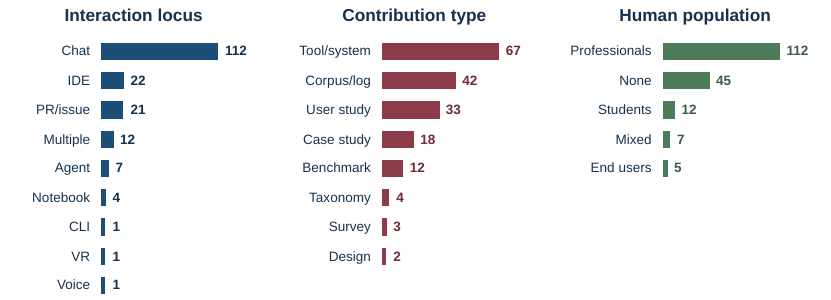}
\caption{The shape of the corpus across three descriptive dimensions
(counts of 181 studies). Standalone chat interfaces account for 62\% of all
interaction loci, and professional developers are the dominant population.}
\label{fig:landscape}
\end{figure}

By primary contribution, the corpus splits into 67 tool and technique papers, 42 conversation-corpus and mining studies, 33 user studies, and 18 case studies and experience reports. Benchmarks number 12, taxonomies 4, broad practitioner surveys 3, and design catalogues 2 (Figure~\ref{fig:landscape}). The 42 corpus studies deserve emphasis because they are the field's distinctive empirical asset: naturalistic records of real developer-model dialogue at scales interaction research rarely sees. Among the shared-link collections \PSg{P24, P30, P52, P125}, the largest curates 29{,}778 prompts with their linked development artifacts \PSr{52}. Pull-request and issue threads are the second kind \PSg{P13, P60, P83, P100, P167}. Most recently, IDE-native session logs reach 11{,}579 real-world sessions \PSr{177}. Table~\ref{tab:corpora} profiles the datasets that anchor this asset.

Populations skew professional: 112 studies engage professional developers, and 45 involve no human population because they analyse artifacts or run simulations. 12 study students, 7 mixed groups, and 5 end users without programming backgrounds \PSg{P12, P45, P168, P178}. Maturity is prototype-heavy: of the studies contributing a system, 79 stop at a research prototype, 13 report deployment in a real setting \PSg{P25, P50, P51, P54, P90, P93, P103, P126, P128, P130, P151, P154, P179}, and 5 remain conceptual designs.

Interaction locus is the field's most consequential skew. The standalone chat window accounts for 112 of 181 studies, against 22 for in-IDE assistants, 21 for pull-request and issue platforms, and 12 spanning several loci. Agent frameworks hold 7, notebooks 4, and the command line, voice, and virtual reality one each \PSg{P9, P56}\PSr{89}. The research lens, in other words, points mostly at the detachable chat panel, while practice has been moving into codebase-aware IDE conversation and agentic surfaces. The corpus's own newest evidence documents that shift. Large-scale IDE-session analysis shows conversational programming operating as progressive specification inside the editor \PSr{177}, and controlled comparisons show how interaction reorganises as autonomy rises \PSr{180}. The trend inside the corpus points the same way: chat's share of each year's studies falls from 11 of 13 in 2023 to 22 of 40 in 2026. IDE plus agent loci rise from 1 to 10 over the same span, and pull-request platforms hold steady at 6 to 9 studies a year. Sections~\ref{sec:rq2} and~\ref{sec:rq5} return to what the chat-window concentration does to the generality of findings.

\begin{table}[!htbp]
\caption{Public conversation corpora anchoring the field's naturalistic evidence; scales as reported by the studies.}
\label{tab:corpora}
\small
\begin{tabular}{@{}llp{2.6cm}p{2.9cm}@{}}
\toprule
\textbf{Corpus study} & \textbf{Locus} & \textbf{Scale} & \textbf{What it captures}\\
\midrule
\PSr{52} DevGPT & shared chat links & 29{,}778 prompts; 19{,}106 code snippets & Developer--ChatGPT conversations linked to source code, commits, and issues\\
\PSr{24} & shared chat links & 2{,}299 conversations & Code-generation dialogues with manual quality review\\
\PSr{13} & PR and issue threads & 580 shared conversations & ChatGPT links shared inside pull requests and issues\\
\PSr{167} & PR-embedded & 289 conversations & In-review ChatGPT use with sentiment and topics\\
\PSr{177} & IDE sessions & 11{,}579 sessions & Real-world AI-assisted IDE sessions with behavioural archetypes\\
\bottomrule
\end{tabular}
\end{table}

\subsection{Models, Languages, Tasks, and Sectors}\label{sec:rq1:models}

The systems conversed with are concentrated: ChatGPT appears in 133 studies, GitHub Copilot in 60, GPT-4 in 56, and Codex in 36. GPT-3.5 appears in 31, Claude in 25, Gemini in 24, and GPT-4o in 21, with open models trailing. The programming languages exercised are equally concentrated: Python is named in 118 studies, Java in 65, and JavaScript in 46, so Python-centric development is a second index on the field's conversational findings.

The task substrate of the conversations is broader than the generation-centred framing suggests. Coded by the software engineering activity each conversation serves, a multi-valued field, general development assistance leads with 88 studies. These are dialogues that range across the lifecycle within a single session rather than serving one task. Code generation follows at 41, design and architecture at 26, code review at 18, and comprehension and onboarding at 12. Debugging and repair hold 8, refactoring 5, operations and continuous integration 4, and testing 3. The dominance of the general category is a finding about the medium itself: developers adopt conversation as a whole-lifecycle instrument, drifting between explanation, generation, and repair inside one session. Corpus analyses of shared chats confirm the drift at the level of individual dialogues \PSg{P31, P34, P52}, and it is one reason single-task benchmarks undersample the phenomenon (Section~\ref{sec:rq5}). The design-and-architecture share, 26 studies, is larger than the tooling on offer would predict and signals that conversational interaction reaches decisions well upstream of code \PSg{P10, P38, P107}. The findings are indexed to the consumer-chat era of these products, whichever vendor a study names. The agentic generation is only beginning to accumulate interaction evidence \PSg{P8, P64, P96, P144, P148, P180}. Authorship is academic-led: 114 studies are authored wholly in academia, 60 are academia-industry collaborations, and 7 are industry-only, so nearly two fifths of the corpus has industrial contact but rarely industrial control. Openness is comparatively healthy: 132 of 181 studies state an available artifact such as a dataset, tool, or replication package. Every study in the corpus is peer reviewed; the one study admitted as a preprint was accepted at ASE 2026 before submission \PSr{177}.

\subsection{Two Solitudes: Production and Review}\label{sec:rq1:sides}

Taking the task side of each study, 150 study code production, 14 study code review, 6 study both, and 11 are cross-cutting. The review side is small and flat: four to five studies a year since 2024 while production adds dozens. The separation runs deeper than volume. The cross-side field operationalises contact at reference level. A study counts as crossing if its full text contains the title of a corpus primary from the other side, a rule the replication package applies mechanically. On that measurement, nine of the 150 production-side studies cite anything from the review and boundary set. Six of the nine reach only the three shared-conversation corpora that straddle the divide \PSg{P13, P100, P167}, and exactly three cite a purely review-side primary \PSg{P82, P122, P155}. Traffic in the other direction is denser in rate but identical in kind: nine of the 20 review-side and both-side studies cite a production-side primary. What they cite is chiefly infrastructure, the DevGPT corpus \PSr{52} and the prompt-pattern catalogue \PSr{6}, with the Programmer's Assistant \PSr{141} the only interaction study cited across the divide more than once. Two literatures are studying the same phenomenon, terse natural language exchanged about code, and are, on this measurement, barely reading each other. Section~\ref{sec:rq3} shows that their failure catalogues nonetheless align cluster for cluster, which is the empirical basis for treating them as one field.

\subsection{Theoretical Grounding}\label{sec:rq1:theory}

The extraction measured, for every study, whether dialogue-theoretic machinery is used as an analytic frame, mentioned in passing, or absent. The result: 23 studies frame their work theoretically, 23 mention a construct in passing, and 135 proceed atheoretically. Of the framed studies, mixed-initiative interaction leads with 9 \PSg{P92, P96, P107, P113, P148, P176, P179}, grounding and common ground follow with 5 \PSg{P59, P61, P74, P162, P178}, conversation analysis with 4 \PSg{P104, P141, P147, P174}, theory of mind with 4 \PSg{P101, P135, P164, P165}, and speech-act theory with 1 \PSr{120}. The pattern within the pattern is more telling than the headline. The theoretically framed studies are disproportionately the ones that produce transferable design knowledge: the proactivity dosing results, the grounding artifacts, the turn-level taxonomies. That pattern suggests the theory debt is not ornamental. Section~\ref{sec:framework} is built to lower the cost of paying it.

\answer{RQ1}{The field holds 181 peer-reviewed studies and grew from 1 to roughly 70 per year within four years. Software engineering venues lead it, with a strengthening HCI minority and a mining-first evidence profile. It concentrates on professional developers conversing in standalone chat windows (62\%) with consumer-era assistants, while practice moves toward IDE and agentic loci. It is prototype-heavy, with 13 real deployments. Its production and review literatures barely cite each other, and only 23 of 181 studies engage dialogue theory as a frame.}

\section{RQ2: The Anatomy of the Conversation}\label{sec:rq2}

This section builds T1, the anatomy that lets the rest of the article speak precisely about conversations. It first disambiguates the field's most overloaded term, and then walks the structural skeleton of Figure~\ref{fig:anatomy}. It then fills in the behavioural flesh: the moves developers make, who holds the initiative, and how context is carried, externalised, or lost.

\subsection{Five Senses of Multi-Turn Interaction}\label{sec:rq2:senses}

Across the corpus, ``multi-turn'' names at least five different interaction regimes, and results obtained under one do not transfer to another. Table~\ref{tab:senses} summarises them. In the first sense, iterative refinement, a single artifact is revised across turns against a fixed goal, the regime of multi-step benchmark decomposition \PSr{39} and multi-requirement evaluation \PSr{97}. In the second, fixed feedback rounds, a protocol grants the model a set number of retries informed by feedback whose type is controlled, the regime of simulated-feedback benchmarks \PSg{P43, P119, P140, P163}. In the third, open-ended task dialogue, a human pursues a task with no scripted turn structure, the regime of most laboratory studies \PSg{P7, P22, P141, P156}. In the fourth, threaded asynchronous discussion, turns are contributions to a persistent multi-party thread anchored to an artifact, the native regime of pull requests and issues \PSg{P13, P83, P100, P167}. In the fifth, longitudinal workflow companionship, the conversation is a working relationship across sessions and days \PSg{P3, P93, P177, P179}. The comparability hazard is concrete. A model that gains from three rounds of execution feedback in sense two may still lose users to churn in sense three. Evidence from sense two is routinely cited as if it licensed claims about senses three through five. Every synthesis claim in this article is therefore indexed to its sense, and Section~\ref{sec:rq5} grades the corpus by the same distinction.

\begin{table}[!htbp]
\caption{Five senses of multi-turn interaction found in the corpus.}
\label{tab:senses}
\small
\begin{tabular}{@{}p{3.4cm}p{4cm}p{3.7cm}@{}}
\toprule
\textbf{Sense} & \textbf{Exemplar studies} & \textbf{Comparability hazard}\\
\midrule
1. Iterative refinement of one artifact & \PSg{P39, P97} & Gains reflect decomposition, not dialogue.\\
2. Fixed feedback rounds & \PSg{P43, P119, P140, P163} & Feedback type and budget are experimenter choices; no human timing or judgement.\\
3. Open-ended task dialogue & \PSg{P7, P22, P141, P156} & Confounds user strategy with system quality; hard to reproduce.\\
4. Threaded asynchronous discussion & \PSg{P13, P83, P100, P167} & Multi-party, artifact-anchored; turns are not conversational adjacency.\\
5. Longitudinal companionship & \PSg{P3, P93, P177, P179} & Effects accrue across sessions; single-session measures miss them.\\
\bottomrule
\end{tabular}
\end{table}

\subsection{Units and Structures}\label{sec:rq2:units}

\begin{figure*}[t]\centering
\includegraphics[width=\textwidth]{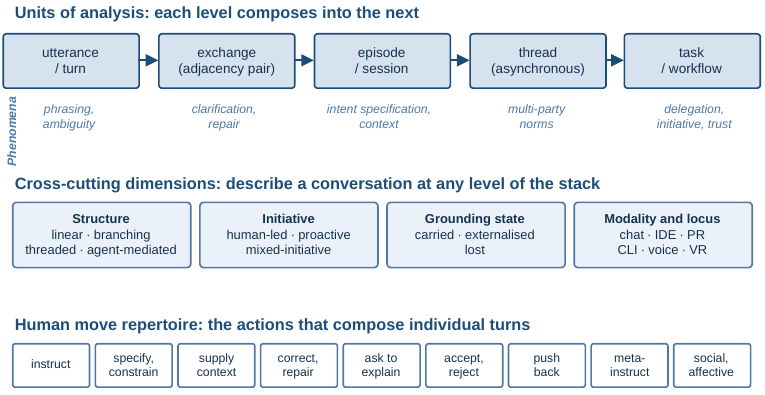}
\caption{T1: the anatomy of developer--LLM conversation, read top to bottom.
The stack orders the five units of analysis, with the phenomena visible only
at each level beneath it; the four dimensions describe a conversation at any
level; the nine moves compose individual turns. Section~\ref{sec:rq2} walks
each band.}
\label{fig:anatomy}
\end{figure*}

The anatomy stacks five units (Figure~\ref{fig:anatomy}). At the base sits the utterance or turn, the unit of prompt-quality studies and of the first-prompt effect, in which the opening formulation measurably sets the trajectory of everything after it \PSr{140}. Turns pair into exchanges, the adjacency-pair unit where question meets answer and instruction meets implementation, and where clarification either happens or does not \PSg{P162, P174}. Exchanges compose into episodes and sessions, the unit at which context windows, memory, and churn become visible \PSg{P57, P121}. Sessions chain into threads when the medium is asynchronous and multi-party, the pull-request case with its own turn-allocation norms. There, only a third of conversations shared in pull requests are multi-turn at all (33.2\%, against 36.9\% in issues) \PSg{P13, P98}. At the top sits the task or workflow, the unit of agentic delegation and of field studies that follow developers across days \PSg{P8, P177, P179, P180}.

The stack is not evenly inhabited. Coding every study's own unit of analysis, the session and episode level holds 109 of 181 studies, exchanges 30, threads 21, and the bare turn only 3. 18 studies never state their unit at all. The concentration carries two lessons. The field has organically settled on the level at which context, memory, and churn become visible, which supports the framework's decision in Section~\ref{sec:framework} to attach intent formation there. The near-empty turn and exchange levels mean that the micro-structure this section describes (adjacency, clarification slots, repair initiation) is documented mostly by the handful of studies built to see it \PSg{P104, P147, P162, P174}.

Four structural dimensions cut across the stack. Structure ranges from the linear transcript of a chat panel through branching exploration and threaded discussion to agent-mediated interaction, in which the human converses with an orchestrator about work done by others \PSg{P47, P64, P96}. The corpus distribution mirrors the locus skew: 141 studies observe linear chat, 21 threaded discussion, 7 agent-mediated structure, and 12 vary across loci. Text is the modality in 141 studies, hybrid graphical interfaces in 38, and voice and embodied interaction in one study each \PSg{P56, P89}. Initiative ranges from strictly human-led to proactive and mixed-initiative designs, treated in Section~\ref{sec:rq2:initiative}. Grounding state describes where the shared understanding lives, carried implicitly in the model's context, externalised into an artifact both parties can inspect, or lost. Modality and locus record the surface, with the distribution of Section~\ref{sec:rq1:kinds} and locus-specific norms. Voice compresses specification into short imperative turns \PSr{89}, notebooks interleave conversation with executable state \PSg{P26, P92, P161}, and virtual reality embodies the interlocutor \PSr{56}.

\subsection{The Move Repertoire}\label{sec:rq2:moves}

\begin{figure}[t]\centering
\includegraphics[width=0.94\linewidth]{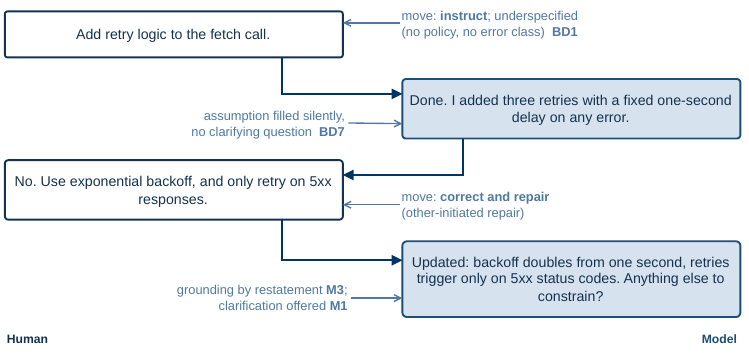}
\caption{A minimal production exchange annotated with the vocabulary of this
review. An underspecified instruction (\bd{1}) is answered with a silent
assumption instead of a question (\bd{7}); the developer performs
other-initiated repair; the revised response restates the constraints,
grounding the exchange (\mech{3}) and opening a clarification slot
(\mech{1}).}
\label{fig:example}
\end{figure}

Independently constructed taxonomies of developer utterances converge on a compact repertoire of nine moves. The sources span pair-programming transcripts \PSr{120}, novice sessions \PSr{171}, professional chat logs \PSg{P37, P82}, turn-level review schemes \PSr{147}, and end-user task communication \PSr{178}. The moves are named in the bottom band of Figure~\ref{fig:anatomy} and illustrated on a minimal exchange in Figure~\ref{fig:example}. Three of the nine do most of the analytic work in this corpus. Specify-and-constrain is the move that grows across a healthy conversation: at IDE scale, sessions open with underspecified instructions and narrow through added constraints, the progressive-specification signature \PSr{177}. Training developers to front-load requirements measurably changes outcomes \PSr{164}. Correct-and-repair is the move that reveals the interaction's asymmetry: humans perform nearly all repair, and studies of steering document a vocabulary of correction strategies from constraint restatement to demonstrative examples \PSg{P92, P132}. Supply-context is the move that most clearly separates experts from novices, who often cannot perform it because they lack the vocabulary to say what the model needs \PSg{P145, P160, P181}. It is costly even for professionals: in observational data-science sessions, nearly 45\% of prompts carried manually assembled context \PSr{26}. The social-and-affective margin (thanks, frustration, politeness rituals) is small but persistent, visible from shared chat logs to pull-request threads \PSg{P1, P13, P166}. It matters because tone is one of the few channels through which the human's state is legible to the system.

\subsection{Initiative}\label{sec:rq2:initiative}

The default regime is question-and-answer with the human doing all the asking, an asymmetry documented directly. Developer-assistant exchanges are structured so that the developer carries the burden of keeping the interaction alive \PSr{174}. Models ask for missing information rarely, even when the request is unanswerable as posed \PSg{P7, P162}. In review threads the questioning that does occur flows overwhelmingly from humans \PSr{98}. The asymmetry is corpus-wide: coded for interaction regime, 158 of 181 studies observe or build strictly human-initiated interaction, and 23 engage a proactive or mixed-initiative design. Against this baseline, that minority forms a coherent proactivity research line, one of the field's clearest success stories in accumulating design knowledge. Its results triangulate from three designs: interface-variant comparisons show that proactive assistance helps only when its timing and prominence are dosed, with intrusive variants losing to restrained ones \PSr{176}. A five-day field deployment quantifies the boundary effect, with interventions at workflow boundaries such as after a commit reaching 52\% engagement while mid-task interventions were dismissed 62\% of the time \PSr{179}. Elicitation studies show the desired granularity of proactive help is itself context-dependent \PSr{113}. Conversation-analytic designs add the mechanism: an assistant that performs insert expansions, asking a short question inside the main exchange, changes the repair economics of debugging \PSg{P104, P174}. The theory the corpus rarely cites predicted the shape of these findings decades ago~\cite{horvitz1999}.

\subsection{Context Postures}\label{sec:rq2:context}

How conversations carry their accumulated constraints splits the corpus into four postures. The default, context carried implicitly, is also the fragile one: constraints silently drop over long sessions, and pair-programming-style transcripts record the moment an earlier decision vanishes from the model's behaviour \PSg{P80, P121}. Externalised grounding moves the state into an artifact both parties can inspect and edit. The artifact can be a specification \PSr{8}, a shared intermediate representation \PSr{114}, generated tests that operationalise intent \PSr{175}, or an editable plan \PSg{P66, P161}. Retrieved context reconstructs grounding on demand from the codebase and history, the posture of context-aware assistants in research and deployment \PSg{P51, P103, P154, P165}. Deliberate reset abandons a polluted context and restarts, a strategy developers use knowingly, consistent with in-the-wild session statistics in which conversations are kept short. At IDE scale the median session holds three messages and the mean is 6.48. Most sessions close within three messages \PSr{177}. Mined chat dialogues average around nine turns even for the most discussion-heavy theme \PSr{31}. The corpus mirrors the default it documents: 146 of 181 studies never state how conversational context is handled at all, and 22 build an explicit mechanism. 12 report context as a problem without treating it, and a single study centres an externalised artifact as its posture. The postures are not equivalent. Section~\ref{sec:rq3} shows the implicit posture generates a whole breakdown cluster, and Section~\ref{sec:rq4} shows the externalised posture is the mechanism family with the strongest cross-side transfer potential.

\answer{RQ2}{Developer-model conversation is best described on a five-level stack from utterance to workflow, crossed by structure, initiative, grounding state, and locus. ``Multi-turn'' covers five non-comparable regimes that any claim must be indexed to. Behaviourally, a nine-move human repertoire recurs across independent taxonomies, and initiative rests overwhelmingly with the human against a maturing proactivity line whose dosing results converge. Four context postures (implicit, externalised, retrieved, reset) determine how conversations age.}

\section{RQ3: Where Conversations Break}\label{sec:rq3}

\begin{figure*}[t]\centering
\includegraphics[width=\textwidth]{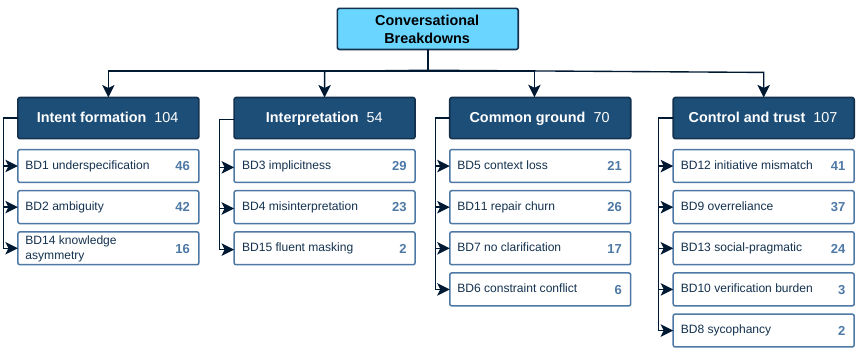}
\caption{T2: the fifteen conversational breakdowns, grouped into four
macro-failures. Chip badges give the number of primary studies evidencing each
breakdown; column totals count study-breakdown pairs, so a study contributes
to every breakdown it reports.}
\label{fig:breakdowns}
\end{figure*}

A breakdown, in this article, is a failure of the conversation rather than of the code: a point where the exchange stops adding shared understanding and starts consuming effort, trust, or correctness. The coding identified fifteen recurring breakdowns. Figure~\ref{fig:breakdowns} groups them into four macro-failures and gives, for each, the number of primary studies in which it is reported, measured, or targeted. Counts are study-breakdown pairs, so a study contributes to every breakdown it evidences. Read as a whole, the taxonomy tells a grounding story~\cite{clark1991}. The four clusters are the four places where common ground can fail to be built, fail to be used, fail to be maintained, and fail to be governed.

\subsection{Intent Formation}\label{sec:rq3:intent}

The first cluster, 104 study-breakdown pairs, sits before the model ever answers: the human's intention does not make it into language the model can act on. Underspecification, \bd{1} with 46 studies, is the field's most documented failure and also its most normal behaviour. At IDE scale the median opening instruction is underspecified by design, with developers filling constraints in later turns \PSr{177}. Prompt-quality analyses of shared conversations find missing context and absent constraints the leading defect classes \PSg{P63, P70, P145}. With 42 studies, ambiguity (\bd{2}) is the distinct failure in which the utterance supports several readings. It is the trigger condition for the clarification mechanisms of Section~\ref{sec:rq4} \PSg{P108, P129, P173} and a measured property of real prompts \PSr{82}. Knowledge asymmetry, \bd{14} with 16, explains who commits the first two failures and why they cannot always self-correct. Novices lack the vocabulary to describe what they want \PSg{P160, P181}, end users cannot name the constructs the model needs \PSr{168}, and even professionals cannot articulate tacit project constraints \PSr{165}. The consequence chain is measured at both ends: mutual misreading, in which the model cannot act on the description and the human cannot diagnose why, is demonstrated experimentally with 120 novices \PSr{181}. The first-prompt effect shows trajectories are set early \PSr{140}.

\subsection{Interpretation}\label{sec:rq3:interp}

The second cluster fails inside the model's reading of a well-formed human contribution. Implicitness, \bd{3} with 29 studies, dominates the review side, where comments are terse, indirect, and dependent on unstated norms. Interpreting what a reviewer wants changed is the explicit hard case of review-comprehension benchmarking \PSr{40} and of confusion-detection work in review threads \PSr{49}. The same colloquial compression appears in production chat \PSg{P82, P116}. Misinterpretation, \bd{4} with 23, is the silent divergence between the developer's mental model and the model's. It is made visible in systems that surface the model's understanding for inspection \PSr{114} and in end-user studies where the receiver's reading is directly compared with the sender's intention \PSr{178}. Fluent masking, \bd{15}, is the most under-documented failure in the taxonomy at 2 studies: output whose surface quality conceals that the request was misunderstood. It is studied directly only as incorrectness detection \PSr{35} and adjacent to sycophantic agreement \PSr{101}. Its scarcity is not evidence of rarity. Section~\ref{sec:rq4} shows it is also nearly untreated.

\subsection{Common Ground Maintenance}\label{sec:rq3:ground}

The third cluster, 70 pairs, covers understanding that was achieved and then lost. With 21 studies, context loss (\bd{5}) is the signature failure of the implicit posture of Section~\ref{sec:rq2:context}: constraints agreed early silently vanish from later behaviour. The loss is documented in long pair-programming sessions \PSr{121} and in practitioner accounts of drifting agents \PSg{P8, P80}. Repair churn (\bd{11}, 26 studies) is the visible symptom: repeated unproductive correction rounds, measured in mined conversations as length without convergence \PSg{P34, P57} and experienced as the loop that ends in abandonment \PSg{P11, P132}. Failure to seek clarification, \bd{7} with 17, is the missing maintenance move: systems answer rather than ask, so misalignments persist until they surface as defects. Review threads show humans asking while models do not \PSg{P98, P162}. The one direct sender-receiver comparison finds models do initiate more feedback than human receivers, yet their clarification requests do not predict success. That locates the failure in question quality rather than in question volume \PSr{178}. Constraint conflict, \bd{6} with 6 studies, is accumulated instructions that contradict, reported where sessions are long and specifications evolve \PSg{P8, P64, P90, P121}. Its thin coverage against its severity in agentic settings makes it a roadmap item.

\subsection{Control and Trust}\label{sec:rq3:trust}

The fourth cluster, 107 pairs, is the largest and the most human: the conversation's governance fails even when its semantics succeed. Initiative mismatch, \bd{12} with 41 studies, is the gap between who should be driving and who is. The gap shows in passive assistants that wait for perfect prompts \PSr{174}, proactive ones that interrupt mid-flow \PSg{P176, P179}, and agents whose autonomy outruns the developer's willingness to delegate \PSg{P148, P180}. Overreliance (\bd{9}, 37 studies) is trust miscalibrated upward: unverified acceptance under time pressure \PSr{157} and observed acceptance of plausible output in observational studies \PSr{22}. It is the well-known automation pattern~\cite{parasuraman1997} now wearing a conversational interface. The social-pragmatic layer, \bd{13} with 24, covers tone, politeness, frustration, and incivility, which shape exchanges measurably in review threads \PSg{P59, P106, P149} and in human-model chat \PSg{P13, P166}. Verification burden, \bd{10}, is the economics of the trust cluster and has only 3 studies. The cost of checking model output can rival the benefit of receiving it, articulated as a design constraint \PSg{P108, P139} but almost never measured. Sycophancy, \bd{8}, closes the taxonomy with 2 studies: models capitulate under pushback, agreeing with corrections that are wrong, demonstrated for novice interactions \PSr{101} and probed in evaluation settings \PSr{64}. The two scarcest breakdowns in this cluster, \bd{8} and \bd{10}, are precisely the two that most directly attack the calibration of trust~\cite{lee2004}. The coverage map of Section~\ref{sec:rq4} turns that gap into a research agenda.

\subsection{One Failure Model for Both Sides}\label{sec:rq3:unify}

Coded side by side, the production and review literatures fill the same four clusters from opposite directions. Production names the human-side entries first: its canonical failures are underspecified intent and churn, because there the human speaks first and the model must read. Review names the model-side entries first: its canonical failures are implicitness and misinterpretation, because there the human discourse already exists and the model must understand or produce it. The correspondences are exact at the breakdown level: review-side implicit comments \PSg{P40, P49} are production-side colloquial prompts \PSg{P82, P116}. The reviewer question that never gets asked by a bot \PSr{98} is the clarifying question the assistant never asks \PSr{162}. Incivility and tone in review threads \PSg{P106, P149} are frustration and politeness in chat \PSg{P13, P166}. Where a breakdown is genuinely one-sided, the asymmetry is itself informative. Verification burden is discussed only in production, yet review is the discipline that institutionalised verification, which is the transfer argument of Section~\ref{sec:rq4:transfer}. One failure model with four clusters covers both literatures. On the citation evidence of Section~\ref{sec:rq1:sides}, this appears to be the first place they have been made to share it.

\answer{RQ3}{Fifteen breakdowns organise into four macro-failures. Intent formation is dominated by underspecification (46 studies) and ambiguity (42), and interpretation by implicitness (29) and silent misinterpretation (23). Common ground maintenance holds churn (26), context loss (21), and absent clarification (17), and control and trust holds initiative mismatch (41), overreliance (37), and social-pragmatic friction (24). Verification burden, sycophancy, fluent masking, and constraint conflict are documented but barely studied. The production and review sides populate the same four clusters from opposite directions, supporting a single failure model for the field.}

\section{RQ4: The Mechanism Catalogue}\label{sec:rq4}

\begin{figure*}[t]\centering
\includegraphics[width=\textwidth]{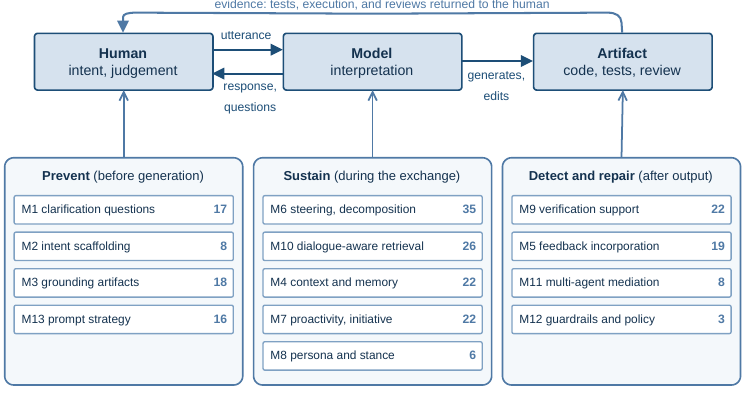}
\caption{T3: the thirteen mechanism classes placed on the conversational loop
at their moment of intervention. Prevention acts with the human before
generation, sustainment acts on the live exchange, and detection and repair
act on produced output; the evidence channel (top) returns artifact signals
to the human. Badges give the number of primary studies per class; a further
64 studies characterise the interaction without proposing a mechanism.}
\label{fig:mechanisms}
\end{figure*}

Of the 181 primary studies, 117 propose, build, or evaluate at least one mechanism against the breakdowns of Section~\ref{sec:rq3}. The remaining 64 contribute characterisation. The coding groups the mechanisms into thirteen classes by their moment of intervention in the conversational loop: before generation, during the exchange, or after output exists (Figure~\ref{fig:mechanisms}). For each class, this section states what the mechanism does, which designs exemplify it, what effect evidence exists, and what trade-off governs its use. Section~\ref{sec:rq4:map} then crosses the catalogue with the breakdown taxonomy.

\subsection{Prevent: Before Generation}\label{sec:rq4:prevent}

\textbf{Clarification-question generation (\mech{1}, 17 studies)} converts silent assumption into explicit negotiation: detect that a request is unanswerable as posed, then ask. The canonical design detects ambiguity by sampling implementations and checking their behavioural consistency, asking targeted questions only when implementations diverge \PSr{173}. Socratic variants plan their question sequences against an estimate of what the user knows \PSr{94}. Retrieval-backed variants ask about the codebase facts they could not find \PSr{150}. Effect evidence is positive where measured, with clarification improving generated-code accuracy in both simulated and human-participant protocols. In the canonical evaluation, asking before answering lifts GPT-4's Pass@1 from 70.96\% to 80.80\% on MBPP-sanitized \PSr{173}. The governing trade-off is question fatigue. Users tolerate few questions, so the design problem is selectivity. The finding that question volume does not predict communication success while question quality does \PSr{178} locates the frontier at when-to-ask policies instead of question generation itself.

\textbf{Intent scaffolding (\mech{2}, 8)} restructures how intent is expressed before any free-form dialogue begins, on the premise that the shape of the opening matters more than its phrasing. Three designs populate the class. Specification-first workflows make the developer author requirements that the agent then implements, moving the negotiation from code back to intent \PSr{8}. Structured elicitation dialogues walk the requirement itself into verifiable form, in one design by conducting the dialogue with requirement owners over a specification whose properties can be checked \PSr{108}. Another design pairs elicitation with long-term memory so that established intent persists across tasks \PSr{110}. Training interventions place the scaffold in the person: teaching requirement-driven prompting measurably improves both the requirements novices write and the output quality they obtain \PSr{164}. The class is small because it competes with the field's default of free-form chat, but it is the natural upstream complement to clarification: \mech{1} recovers missing intent reactively, \mech{2} prevents the omission.

\textbf{Grounding artifacts (\mech{3}, 18)} externalise the common ground into an object both parties can inspect and edit, directly attacking the implicit-context fragility of Section~\ref{sec:rq2:context}. Designs include shared intermediate representations synchronised between developer and model \PSr{114}, grounded abstraction layers \PSr{61}, and editable program representations for end users \PSr{12}. A fourth design uses tests as executable statements of intent, where choosing among generated tests is simultaneously disambiguation and verification. A user study reports more accurate developer judgement of generated code and lower cognitive load \PSr{175}.

\textbf{User-side prompt strategy (\mech{13}, 16)} places the mechanism in the human: pattern catalogues \PSg{P6, P30, P70}, empirically derived prompt-quality attributes \PSr{63}, and strategy studies \PSg{P29, P109}. Its boundary is equity: strategies presuppose exactly the articulation ability that \bd{14} shows novices lack, which argues for pairing every user-side strategy with a system-side counterpart.

\subsection{Sustain: During the Exchange}\label{sec:rq4:sustain}

\textbf{Steering and decomposition (\mech{6}, 35 studies)} is the largest class. It keeps a live exchange on course through task decomposition \PSr{39}, checkpoints and undo, and editable plans that let the human manipulate the model's intended actions before execution \PSg{P66, P161}. Correction vocabularies developers use round out the class \PSg{P92, P132}. Its accumulated lesson is that control surfaces beat prompt cleverness: giving the human something structural to grab (a plan, a step list, a diff boundary) outperforms advising them to phrase requests better.

\textbf{Dialogue-aware retrieval (\mech{10}, 26)} feeds the exchange the context it is about, conversational retrieval-augmented generation over codebases and documentation \PSg{P45, P51, P154, P165}. It is the mechanism most represented among real deployments, where context quality, not model choice, is repeatedly the reported bottleneck \PSg{P25, P103}.

\textbf{Context and memory management (\mech{4}, 22)} maintains the session state that retrieval does not: history summarisation, selective carry-over, and memory architectures \PSg{P20, P79, P103}. \textbf{Proactivity and initiative (\mech{7}, 22)} moves the system from answering to contributing, with the dosing evidence of Section~\ref{sec:rq2:initiative}. The evidence spans variant comparisons \PSr{176}, boundary-timing field results \PSr{179}, granularity elicitation \PSr{113}, and conversation-analytic insert expansions \PSg{P104, P174}. \textbf{Persona and stance (\mech{8}, 6)} engineers the assistant's social behaviour rather than its competence, from deliberate persona construction \PSr{2} to the restrained, deferential stance found effective in a workplace assistant \PSr{141}. The class extends beyond text: a reconfigurable voice assistant lets developers redefine the interaction vocabulary itself on the fly \PSr{89}. Human-rating studies of pair-programming dialogue ground stance choices in how responses are received \PSr{86}, and an emotion-focused case study documents what current assistants still miss in the affective channel \PSr{166}. What the class conspicuously lacks is a test of its hardest claim. A stance engineered to resist capitulation under wrong pushback, the anti-sycophancy design argued for architecturally \PSr{64}, has not been evaluated against \bd{8}, a point the map below sharpens.

\subsection{Detect and Repair: After Output}\label{sec:rq4:repair}

This is the moment at which the artifact already exists and the conversation turns to checking and fixing it, and it divides into two subtypes. Output-level verification runs detectors over the response itself, such as incorrectness classifiers that flag likely-wrong generations before a developer accepts them \PSr{35}. Process-level verification instead exposes why the model produced what it did, through in-IDE explanations and provenance that let a developer interrogate a suggestion rather than trust it wholesale \PSg{P21, P156}. \textbf{Verification support (\mech{9}, 22 studies)} spans both. On the review side the same class appears as a social-repair subsystem: detectors for reviewer confusion \PSr{49}, sentiment \PSr{106}, emotion causes \PSr{149}, and toxicity \PSr{68} surface where a human thread has broken down. They mostly stop at detection, though. The repair is handed back to people rather than conducted in dialogue, an asymmetry the coverage map of Section~\ref{sec:rq4:map} makes structural.

\textbf{Feedback incorporation (\mech{5}, 19)} closes the loop by feeding evidence back into the next turn, and the corpus shows the channel matters as much as the act. A controlled comparison separates compilation feedback, execution feedback under varying test coverage, and model-generated verbal feedback, and finds their value ordered rather than interchangeable, with grounded execution signals outperforming verbal reformulation \PSr{43}. Debugging dialogues that route test and runtime output back to the model \PSr{28} and iterative review-refinement loops \PSr{127} instantiate the same principle on different evidence. \textbf{Multi-agent mediation (\mech{11}, 8)} distributes the work across specialist agents with distinct roles, prompts, tools, and memory that plan and delegate among themselves under human oversight \PSg{P54, P96}. Critic and reviewer configurations are the most common \PSg{P47, P75}. The open question, unresolved in the corpus, is whether the inter-agent conversation reduces the human's verification burden or merely relocates it behind a longer trace. \textbf{Guardrails and policy (\mech{12}, 3)} is the organisational layer that shapes the conversation from outside the interface. Its three studies mark out the space. An interview study of company policy finds that managers name the absence of clear rules of engagement, not model capability, as the risk, especially for less experienced developers accepting output uncritically \PSr{102}. An architectural proposal builds accountability, openness, and traceability into the AI-IDE itself, so that governance is a property of the tooling rather than a document beside it \PSr{21}. A generation-native environment demonstrates the executable end of the same idea: it sandboxes every model-initiated action, so the damage a conversation can do is bounded by construction \PSr{66}. The class is thin in the research literature and, as the next subsections show, conspicuously thicker in the deployment reports.

\subsection{The Coverage Map}\label{sec:rq4:map}

\begin{figure*}[t]\centering
\includegraphics[width=\linewidth]{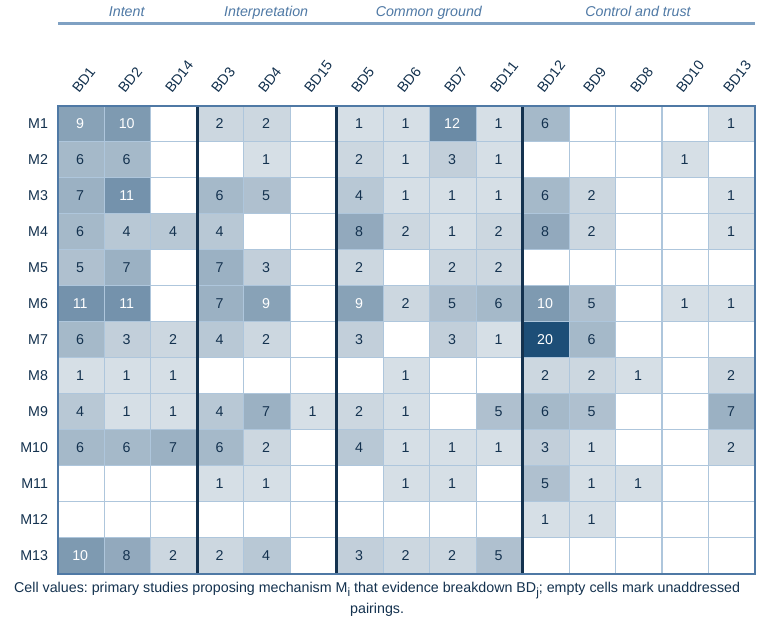}
\caption{The breakdown coverage map (T2 $\times$ T3). Rows are the thirteen mechanism classes of Figure~\ref{fig:mechanisms}, M1-M13, defined individually in Section~\ref{sec:rq4}; columns are the fifteen breakdowns of Figure~\ref{fig:breakdowns}, BD1-BD15, defined individually in Section~\ref{sec:rq3}, in the same four macro-failure grouping. Dense columns mark well-served breakdowns; sparse columns, notably sycophancy (BD8), verification burden (BD10), fluent masking (BD15), and constraint conflict (BD6), identify documented failures that current mechanisms do not target.}
\label{fig:matrix}
\end{figure*}

Figure~\ref{fig:matrix} crosses the fifteen breakdowns with the thirteen mechanism classes. A cell counts the primary studies that propose a mechanism of that class and evidence that breakdown. Three readings organise the map. First, the dense region is rational: the largest breakdown, underspecification, meets the most mechanisms, with clarification, scaffolding, grounding artifacts, and prompt strategy all converging on it. Steering, the largest class, covers context loss (9 studies) and repair churn (6), while retrieval concentrates on knowledge asymmetry (7).  Second, the sparse columns are the finding: sycophancy (\bd{8}) is met by no dedicated mechanism, its nearest neighbours being persona work that has not tested capitulation resistance. Verification burden (\bd{10}) meets only intent scaffolding and steering, one study each, and no verification-support study is coded against it.  Fluent masking (\bd{15}) meets only the incorrectness-detection line. Constraint conflict (\bd{6}) meets memory mechanisms that do not model contradiction. Third, the map is asymmetric by side. Review-side mechanisms are detection-heavy (sentiment, confusion, incivility classifiers), with almost no dialogic repair. Only one review-side study is coded under clarification \PSr{98}, despite the review literature documenting exactly the interpretive failures that clarification addresses.

\subsection{Transfer and What Deployments Teach}\label{sec:rq4:transfer}

The catalogue's structure suggests specific cross-side transfers that the citation-isolated literatures have not attempted. Clarification generation (\mech{1}) could be applied to ambiguous review comments before a bot acts on them. Grounding artifacts (\mech{3}) could travel as reviewable intent statements attached to model-generated pull requests. In the reverse direction, review's institutionalised verification culture could be the template for pricing \bd{10} in production tooling. The thirteen deployments \PSg{P25, P50, P51, P54, P90, P93, P103, P126, P128, P130, P151, P154, P179} add three lessons that prototypes rarely surface: context beats cleverness, with retrieval and codebase grounding cited as the difference between adoption and abandonment \PSg{P25, P103}. Conversational telemetry is an instrument, with deployed systems mining their own dialogues for quality signals \PSg{P126, P128}. The surrounding organisation (policy, review gates, accountability) shapes the conversation as much as the interface does \PSg{P90, P151}.

\answer{RQ4}{Thirteen mechanism classes organise 117 mechanism-bearing studies by moment of intervention. The moments are prevent (clarification, scaffolding, grounding artifacts, prompt strategy), sustain (steering 35, retrieval 26, memory 22, proactivity 22, stance 6), and detect-and-repair (verification 22, feedback 19, multi-agent 8, guardrails 3). The coverage map shows dense, rational investment against underspecification, churn, and context loss, and four documented breakdowns with essentially no dedicated mechanism: sycophancy, verification burden, fluent masking, and constraint conflict. Review-side mechanisms are mostly detectors. The clarification and grounding families are the field's readiest cross-side transfers.}

\section{RQ5: How the Field Knows What It Knows}\label{sec:rq5}

The claims of Sections~\ref{sec:rq2} through~\ref{sec:rq4} are only as strong as the evidence beneath them. This section grades that evidence on three axes, interaction realism, evaluated turn regime, and interlocutor authenticity, and then examines measures and methodological rigour.

\subsection{Realism and Regimes: The Evidence Map}\label{sec:rq5:map}

\begin{figure}[t]\centering
\includegraphics[width=0.9\linewidth]{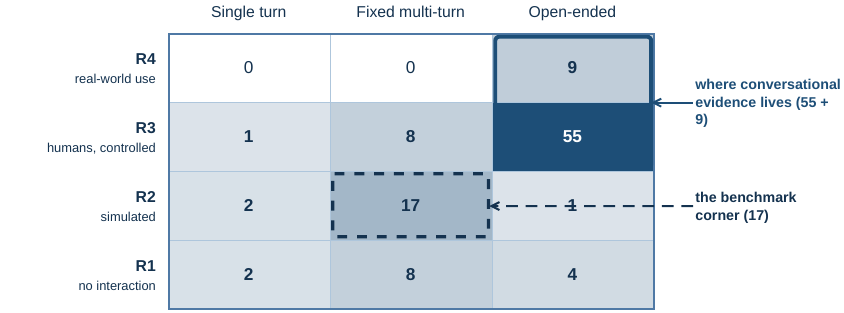}
\caption{The evidence map: interaction realism against evaluated turn regime.
The solid frame, open-ended dialogue with real humans (R3, R4), carries most
of the behavioural evidence; the dashed frame is the benchmark corner of
simulated interaction under fixed feedback rounds; single-turn evaluation has
nearly vanished. Counts cover the 107 studies with a protocol-defined turn
regime; the remaining 74 (corpora, surveys, conceptual work) have no regime
to place.}
\label{fig:evidence}
\end{figure}

Figure~\ref{fig:evidence} places the 107 studies with a protocol-defined turn regime on a grid of realism tier against regime. Two corners organise the field. The benchmark corner, simulated interaction under fixed feedback rounds (R2, 17 studies), is where multi-turn capability claims are manufactured. It is reproducible and scalable, and it sits two levels of the conversation stack below the open-ended, session-level behaviour that Sections~\ref{sec:rq2} and~\ref{sec:rq3} identify as the interesting part. The lived corner, real humans in open-ended dialogue, holds 55 controlled studies (R3) and 9 field studies (R4), and it is where the breakdown evidence and the proactivity results come from. The near-extinction of single-turn evaluation, 5 studies, shows the field has internalised that single-shot measurement misses the phenomenon. The thinness of the R4 row, 49 studies overall and only 9 with open-ended protocols, shows how little of the evidence base observes conversation where it lives. Realism overall splits 33/33/66/49 across R1 through R4: 64\% of the corpus involves real humans, a healthier profile than the benchmark discourse suggests, but one carried largely by one-session laboratory studies.

\subsection{Interlocutors and the Simulation Debt}\label{sec:rq5:sim}

Who is on the human side of the evaluated conversation? Real humans in 76 studies, replayed logs of past humans in 56, nobody in 27, simulated users in 13, and pure automated feedback in 9. The 13 simulated-user studies matter beyond their count because they anchor the benchmark corner. Simulated developers answer clarifying questions \PSr{173}, provide verbal feedback of controlled types \PSg{P43, P119, P163}, and stand in for users at a scale humans cannot \PSr{94}. Exactly one study in the corpus validates its simulation against real human behaviour, comparing simulated with actual user interaction in the same protocol \PSr{175}. Everywhere else, fidelity is assumed. The risk is not hypothetical: the breakdown taxonomy is full of behaviours (question fatigue, trust miscalibration, satisficing acceptance) that a scripted or LLM-driven user does not exhibit unless designed to. The one direct human-model comparison of feedback behaviour found model receivers systematically unlike human ones \PSr{178}. Wizard-of-Oz designs, one study \PSr{120}, remain the underused middle path.

\subsection{Measures, Benchmarks, and Rigour}\label{sec:rq5:measures}

Outcome measures are broad but artifact-centred in a specific way the coding makes visible. Counted as metric families per study (a multi-valued field), satisfaction and usability instruments appear in 108 studies, code-quality assessment in 87, trust and reliance ratings in 70, some rating of dialogue quality in 43, cognitive load in 42, time efficiency in 30, turn-count efficiency in 24, strict functional correctness in 21, and acceptance rates, the review side's native currency, in 14. The profile corrects a caricature. The corpus is not wall-to-wall pass@k, because two thirds of it involves real humans whose experience is instrumented. The sharper deficit sits inside the dialogue-quality family, where what is measured is predominantly response-level rating, a turn judged in isolation. Process measures of the conversation as a trajectory (turns to convergence, repair counts, grounding cost, question quality) remain confined to the emerging instrument line below. The descriptive debt is measurable at the simplest level: 111 of 181 studies report no quantitative statistic of conversation length at all. Even the field's basic distributions, how long dialogues run and when they are abandoned, rest on the minority of studies that count. Table~\ref{tab:bench} lists the recurring benchmarks, where pass@k and test-pass rates do dominate. Their recurrence gives the field comparability. Every one of them scores final artifacts, though. A model that reaches correctness through an expensive, churning dialogue is indistinguishable from one that converges cleanly, precisely the difference this review's subject matter turns on.

\begin{table}[!htbp]
\caption{Benchmarks recurring in three or more primary studies.}
\label{tab:bench}
\small
\begin{tabular}{@{}lcl@{}}
\toprule
\textbf{Benchmark} & \textbf{Studies} & \textbf{Native regime (Section~\ref{sec:rq2:senses})}\\
\midrule
HumanEval & 24 & single artifact, sense 1-2\\
MBPP & 13 & single artifact, sense 1-2\\
SWE-bench & 11 & repository task, sense 1, increasingly agentic\\
QuixBugs & 8 & repair, sense 1-2\\
CodeContests & 4 & single artifact, sense 1\\
HumanEval+/MBPP+ & 3 each & hardened variants, sense 1-2\\
BigCodeBench, Defects4J & 3 each & task suites, sense 1-2\\
\bottomrule
\end{tabular}
\end{table}

Methodological rigour is mixed in ways the extraction quantifies. Among the 79 tool and benchmark studies, 47 compare against a baseline and 32 do not. Only 12 studies anywhere in the corpus report an ablation, so mechanism papers rarely isolate which component earns the effect. Statistical treatment splits into 19 studies reporting inferential statistics with effect sizes, 47 inferential without, 28 with explicit qualitative rigour procedures, 27 descriptive-only, and 60 with no statistical treatment. Threats to validity are discussed in 156 of 181 studies, and 132 state an available artifact. The profile, in short, is of a field whose reporting hygiene is adequate and whose comparative and causal hygiene is not yet.

\subsection{Toward Conversational Instruments}\label{sec:rq5:instruments}

A measurement line is emerging that treats the conversation, not the artifact, as the thing to score. Rubric-based quality assessment of task dialogues was developed and validated in a deployed product context \PSr{128}, and turn-level interaction taxonomies enable behavioural coding at scale \PSr{147}. Implicit-signal mining reads success and frustration from deployed conversation logs \PSr{126}. Live, human-in-the-loop evaluation platforms add a fourth instrument \PSr{130}. What is missing is standardisation: no shared definitions of turns-to-convergence or grounding cost, and no validated simulated user to make such measures cheap. No reporting norm indexes claims to the regimes of Section~\ref{sec:rq2:senses} either. Section~\ref{sec:framework} folds the missing pieces into the framework's evaluation-audit procedure, and the roadmap makes them concrete.

\answer{RQ5}{Evidence concentrates in two corners. A simulated, fixed-round benchmark corner (17 studies) manufactures multi-turn claims two stack levels below the sessions tools target. A lived corner of open-ended human studies (55 controlled, 9 field) carries the behavioural findings. Simulated users anchor the former yet are validated against humans in exactly one study. Measures score final artifacts, not conversations. Baselines are missing in 32 of 79 tool and benchmark studies, ablations in all but 12. An instrument line for scoring dialogue itself is emerging but unstandardised.}

\section{The Common Ground Framework}\label{sec:framework}

\begin{figure*}[t]\centering
\includegraphics[width=\textwidth]{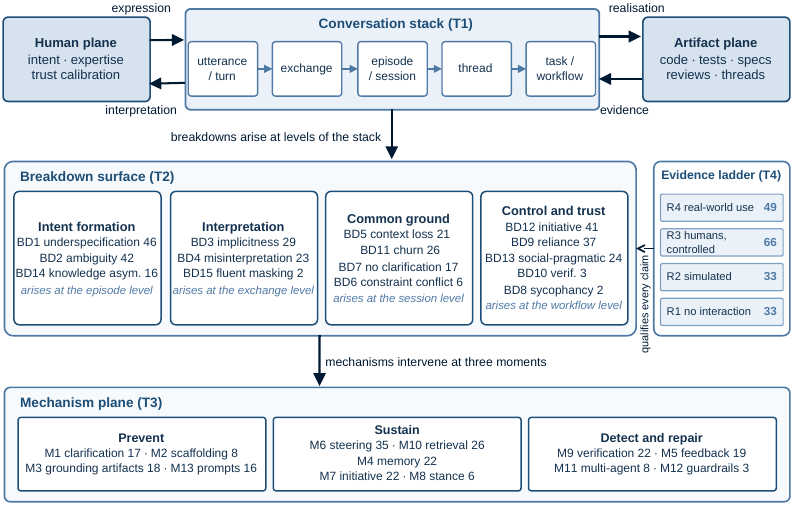}
\caption{The Common Ground Framework for conversational software engineering,
read as four layers. Development is sustained grounding between a human plane
and an artifact plane, carried across the levels of the conversation stack
(layer~1). Breakdowns arise on those levels, and the surface groups them into
four macro-failures with the stack level each attaches to (layer~2).
Mechanisms intervene against the breakdowns at three moments (layer~3); the
detailed breakdown-by-mechanism mapping is the coverage map of
Figure~\ref{fig:matrix}. Every claim about any layer carries a tier from the
evidence ladder. Section~\ref{sec:framework} defines each component and gives
the usage procedures.}
\label{fig:framework}
\end{figure*}

The preceding sections produced four structures: an anatomy (T1), a failure taxonomy (T2), a mechanism catalogue (T3), and an evidence profile (T4). This section integrates them into a single reference model, the Common Ground Framework (Figure~\ref{fig:framework}), and defines the procedures that make it reusable. The framework's premise comes from Section~\ref{sec:background:theory}: conversational software engineering is sustained grounding~\cite{clark1991,clark1996} between a human plane and an artifact plane. Intent, expertise, and trust live on the human plane, and code, tests, specifications, reviews, and threads live on the artifact plane. The conversation stack is the medium through which the two are kept aligned.

\subsection{Components}\label{sec:framework:components}

\textbf{The planes and the loop.} The human plane expresses intent into the conversation, and the conversation realises that intent into artifacts. Artifacts return evidence (tests, execution, reviews) into the conversation, and the conversation returns interpretations and questions to the human. Every mechanism in T3 and every breakdown in T2 lives on one of these four crossings.

\textbf{The stack with breakdowns attached.} The five levels of T1 carry diagnostic content: each localises failure. At the utterance level live ambiguity (\bd{2}) and implicitness (\bd{3}): properties of single contributions. At the exchange level live misinterpretation (\bd{4}), absent clarification (\bd{7}), and fluent masking (\bd{15}): properties of a pair of turns. Intent formation (\bd{1}, \bd{14}) is an episode-level property, because intent is progressively specified across an episode rather than stated in one utterance \PSr{177}. At the session level live context loss (\bd{5}), constraint conflict (\bd{6}), and churn (\bd{11}): failures of accumulated state. At the thread and workflow levels live initiative mismatch (\bd{12}), overreliance (\bd{9}), verification burden (\bd{10}), and the social-pragmatic layer (\bd{13}): failures of governance across a working relationship. The attachment rule gives the framework its diagnostic power: a symptom names a level, and a level shortlists its breakdowns.

\textbf{The mechanism plane.} T3's three moments (prevent, sustain, detect-and-repair) sit beneath the breakdown surface. The coverage map of Figure~\ref{fig:matrix} is the framework's routing table from breakdown to candidate mechanism, including the cells it shows empty.

\textbf{The evidence ladder.} Every claim attached to any component carries a tier, R1 through R4, and a regime sense from Section~\ref{sec:rq2:senses}. The ladder is a qualifier, not a ranking of worth: R2 benchmarks are the right instrument for exchange-level capability, and R4 field studies for workflow-level behaviour. The framework's rule is only that a claim's tier and level travel with it.

\subsection{Procedure 1: Diagnosing a Conversational Tool}\label{sec:framework:diagnose}

Given a symptom in a deployed or prototype assistant: (1) place the symptom on the stack. (2) Shortlist the breakdowns attached at that level. (3) Check upstream one level, because session-level symptoms are routinely caused by episode-level failures. (4) Consult the coverage map for mechanism classes with evidence against the shortlisted breakdowns. (5) Read the tier of that evidence before committing engineering effort. Worked example: ``users keep regenerating and abandoning sessions.'' The symptom is churn, \bd{11}, a session-level failure. The map shows steering (\mech{6}), prompt strategy (\mech{13}), and verification support (\mech{9}) as the evidenced responses. Step 3 is where the framework earns its keep. If opening instructions are underspecified and the assistant never asks, the cause is episode-level \bd{1} with exchange-level \bd{7}. The evidenced response is clarification (\mech{1}) and grounding artifacts (\mech{3}), whose effect evidence includes human-participant protocols \PSg{P173, P175}. Treating churn with better steering when the failure is upstream intent is precisely the error the level attachment prevents.

\subsection{Procedure 2: Positioning a Study}\label{sec:framework:position}

A new study locates itself with four coordinates, each answering a question a reader would otherwise have to reconstruct. The stack level fixes which unit of conversation is under study, and the regime sense (Section~\ref{sec:rq2:senses}) fixes which of the five incompatible readings of multi-turn is meant. The interlocutor coordinate says whether the human side is real, replayed, or simulated, and the realism tier says how far the evidence sits from deployed use. Together they are one sentence in an evaluation section. A benchmark of fixed feedback rounds reports exchange level, sense~2, simulated interlocutor, R2. A five-day field deployment reports workflow level, sense~5, real humans, R4. The two coordinate sets make immediately visible that the two evaluations are not measuring the same thing, even when both advertise multi-turn results. The payoff is twofold. For the individual paper, the coordinates are an act of comparative honesty: they state plainly what a result can and cannot support. They would have prevented the routine citation slippage of Section~\ref{sec:rq2:senses} in which fixed-round simulated findings are cited as evidence for open-ended human claims. For the field, they make the corpus mergeable: results sharing coordinates can be pooled, and results that differ can be stratified rather than silently averaged. That is the precondition for the cumulative evidence the area currently lacks.

\subsection{Procedure 3: Auditing an Evaluation}\label{sec:framework:audit}

An evaluation is audited by comparing the level of its claim with the level of its measurement, and a mismatch is a defect regardless of how strong the numbers are. Pass@k after k feedback rounds measures the exchange-to-episode range and cannot support session-level claims such as reduced churn or workflow-level claims such as calibrated reliance. In the same way, a satisfaction score gathered after a single laboratory session cannot support companionship claims that accrue only across days of real use \PSr{179}. A deployment's adoption metric cannot substitute for a controlled correctness comparison it never ran. The audit then adds two checks drawn from T4. The first concerns the interlocutor. If the human side is simulated, ask whether the simulation's fidelity has been validated against real behaviour. In this corpus that means comparing simulated and human responses in the same protocol, a validation performed exactly once \PSr{175}. The second concerns the measure. Ask whether any instrument prices the conversation itself: its turns, repairs, and grounding cost. If none does, two systems of equal final correctness but unequal dialogue cost score identically, and the review's entire subject matter goes unmeasured. Because both checks reduce to a level comparison and two yes-or-no questions, a reviewer can apply the procedure as a short checklist against any evaluation section, which is its intended use.

\subsection{Falsifiability and Extension}\label{sec:framework:falsify}

A reference model should make commitments that evidence can break, and this framework makes four. First, the level-attachment rule predicts that a mechanism aimed at a level other than its breakdown's will underperform one aimed at the attached level. The worked churn example of Section~\ref{sec:framework:diagnose}, where session-level steering loses to episode-level clarification when the true fault is upstream, is a direct test. A study showing the reverse would falsify the rule. Second, the interlocutor coordinate predicts that simulated-user results diverge from human results on grounding-sensitive tasks until the simulation is validated. A validated simulator that still tracked human outcomes would count against the sharpness of the R2-R3 distinction. Third, the initiative findings predict that proactivity exhibits the boundary-timing dose-response already observed \PSg{P176, P179} wherever the workflow level is instrumented, a prediction that generalises to loci the corpus has not yet reached. Fourth, the unification claim predicts that the same four breakdown clusters exhaust the failures found on any new interaction locus. A locus exhibiting a fifth, irreducible cluster would extend the taxonomy and bound its generality. Extension is deliberately procedural: a new breakdown or mechanism enters as a code with a written definition and an explicit list of the studies that evidence it. That is exactly how the replication package stores the current fifteen and thirteen. Any change to a definition triggers the re-check of all previously coded studies described in Section~\ref{sec:method:extraction}, so the framework can absorb the next shift without being rebuilt.

\subsection{Invariance Under the Agentic Shift}\label{sec:framework:agentic}

The framework is designed to survive the field's next locus. As autonomy rises, conversation does not disappear. It migrates up the stack, from utterance-level instruction toward workflow-level delegation, checkpointing, and review \PSg{P8, P177, P180}. The breakdowns persist in new clothes: an agent's drifting plan is \bd{5}. A checkpoint the human rubber-stamps is \bd{9}. A plan the human edits before execution is \mech{3} operating at the workflow level \PSg{P66, P161}. Because the framework's primitives are grounding operations rather than interface features, the same diagnosis, positioning, and audit procedures apply unchanged to agentic tooling. That property is what makes it a reference model rather than a snapshot.

\answer{the synthesis objective}{The Common Ground Framework integrates T1 through T4 into one model: a five-level conversation stack between human and artifact planes, with breakdowns attached to the levels where they arise. Mechanisms are placed at three intervention moments with the coverage map as routing table, and an evidence ladder qualifies every claim. Three procedures (diagnosis, positioning, audit) operationalise it, and its predictions are stated so that future studies can break it.}

\section{Discussion and Roadmap}\label{sec:discussion}

\subsection{Three Reframings}\label{sec:disc:reframe}

The synthesis supports three changes in how the area describes itself. First, from prompt engineering to grounding engineering. The prompt-centric framing locates the problem in the human's opening move. The evidence locates it in the maintenance of common ground across an episode: intent is progressively specified rather than stated \PSr{177}, and trajectories are set by early grounding acts \PSr{140}. The highest-leverage mechanisms (clarification, grounding artifacts, steering surfaces) are all grounding operations. The corpus itself prices the two framings: prompt-strategy work (\mech{13}) numbers sixteen studies, while the grounding-side families it competes with (clarification, grounding artifacts, and context and memory) together number fifty-seven. The task profile explains why no opening move can carry an episode: with general development assistance the largest activity at 88 studies, sessions drift across generation, explanation, and repair. The information an episode will need is not knowable when it opens. The guidance literature is already migrating with this evidence. It moves from pattern catalogues \PSr{6} through requirement-driven training \PSr{164} to system-side detection of the prompt knowledge gaps that novices cannot close from their side \PSr{145}. Prompt guidance also carries an equity cost, presupposing articulation ability that novices measurably lack \PSg{P160, P181}. System-side grounding does not.

Second, from answer quality to conversation quality. Current evaluation prices the artifact and ignores the dialogue that produced it (Section~\ref{sec:rq5:measures}). The measurement ledger makes the gap concrete: some rating of dialogue quality appears in 43 studies, but what is rated is predominantly a response judged in isolation. Only 24 studies price efficiency in turns. 111 of 181 report no statistic of conversation length at all, so the field cannot yet answer distributional questions as basic as how long its own object of study runs. A field about conversation needs conversation-native measures, turns to convergence, repair frequency, question quality, grounding cost, and the beginnings exist in the instrument line \PSg{P126, P128, P130, P147}. The interlocutor ledger explains why standardisation stalls: 76 studies can measure process on real humans, at real-human cost. 56 measure on replayed logs, where the process is frozen and cannot respond to a mechanism. The 13 simulated-user studies that could make process metrics cheap and repeatable rest, corpus-wide, on a single fidelity validation \PSr{175}. Two artifacts are missing: standardised process measures and a validated cheap interlocutor to run them against.

Third, from two literatures to one dialogue discipline. Production and review study the same communicative substance and populate the same failure model from opposite directions (Section~\ref{sec:rq3:unify}), yet cite each other almost never (Section~\ref{sec:rq1:sides}). The citation analysis also sharpens what a bridge would be made of: the few crossings that do exist flow through shared data rather than shared findings. The DevGPT corpus \PSr{52} and the prompt-pattern catalogue \PSr{6} carry most of the traffic, and only one interaction study is cited across the divide more than once \PSr{141}. Infrastructure, not argument, is the current interlingua, which points at the deliberate remedy: corpora and benchmarks built as boundary objects. Review threads can ship alongside production chats as the straddling corpora already do \PSg{P13, P167}. Evaluation suites can score the same dialogue skill, asking before acting on an ambiguous instruction, in both a generation harness and a review harness. The unification names concrete transfers: clarification for ambiguous review comments, grounding artifacts for agent-authored pull requests, and review's verification culture for production's unpriced \bd{10}. Neither literature will build them while facing away from the other. And the transfers run in reverse: production's initiative-dosing results \PSg{P176, P179} bear directly on when a review bot should speak at all. Production's sycophancy evidence \PSr{101} is a warning about what a deferential review assistant will do to approval decisions.

\subsection{Implications for Practice}\label{sec:disc:practice}

For tool builders, the framework's diagnosis procedure is the actionable summary, and five defaults follow from the evidence. Ask selectively: when-to-ask policies beat question volume \PSg{P173, P178}. Externalise state early, since implicit context is the posture that generates the maintenance cluster \PSg{P114, P175}. Time initiative to workflow boundaries and keep it dismissible \PSg{P176, P179}. Ship verification support with generation, because unpriced checking cost is where trust calibration fails \PSg{P35, P156}. Fifth, design for disposable sessions. With the in-the-wild median at three messages per session and deliberate reset a documented strategy \PSr{177}, the realistic unit of persistence is not the chat transcript but the artifact that survives it. Restart should be cheap, and the established constraints should ride in an externalised object rather than in the doomed context window \PSg{P8, P114}.

For engineering organisations, the deployment reports and the policy evidence converge on four moves. Invest in context infrastructure before model sophistication: that is the difference between adoption and abandonment the industrial cases report \PSg{P25, P103}. Mine conversational telemetry as a first-class quality signal \PSg{P126, P128}. Treat conversation literacy as trainable, since requirement-driven interaction training shows measurable effect \PSr{164}. Close the policy vacuum: managers name missing rules of engagement, not model capability, as the operational risk \PSr{102}. The architectural work shows accountability can be built into the tooling rather than kept in a document beside it \PSg{P21, P66}.

For benchmark and simulation authors, the immediate norms are three: label the turn regime of every result per Section~\ref{sec:rq2:senses}. Validate simulated users against human behaviour per \PSr{175} before simulated results are cited as human results. Build the next corpora as boundary objects, pairing production chats with review threads the way the straddling datasets already do \PSg{P13, P167}, so that the two literatures inherit a shared substrate by default.

\subsection{A Research Roadmap}\label{sec:disc:roadmap}

Table~\ref{tab:roadmap} derives ten directions from the empty regions of the coverage map and the deficits of the evidence profile. Each names the gap it answers and a success signal that would show the gap closing.

\begin{table}[!htbp]
\caption{Ten research directions derived from the coverage map (Figure~\ref{fig:matrix}) and the evidence profile (Section~\ref{sec:rq5}).}
\label{tab:roadmap}
\small
\begin{tabular}{@{}p{0.55cm}p{3.8cm}p{2.9cm}p{3.4cm}@{}}
\toprule
\textbf{\#} & \textbf{Direction} & \textbf{Grounded in} & \textbf{Success signal}\\
\midrule
R1 & When-to-ask policies for clarification: model the economics of asking versus assuming & \bd{7}$\times$\mech{1}; \PSg{P173, P178} & Policies that beat always-ask and never-ask on human time and correctness\\
R2 & Sycophancy in code settings: measurement and resistance & \bd{8} at 2 studies; \mech{8} untested & A capitulation benchmark and a stance design that holds under wrong pushback\\
R3 & The economics of verification burden & \bd{10} at 3 studies & Burden measured in deployed settings; mechanisms priced by burden reduced\\
R4 & Detectors for fluent masking & \bd{15}$\times$\mech{9}; \PSr{35} & Miscommunication caught before acceptance at useful precision\\
R5 & Constraint tracking across sessions and agents & \bd{6}$\times$\mech{4}; \PSg{P8, P121} & Contradiction surfaced to the user with provenance\\
R6 & Validated user simulation & one validation \PSr{175} & A fidelity-report norm; simulators calibrated against human corpora\\
R7 & A conversational evaluation standard: process metrics, regime labels & Section~\ref{sec:rq5}; \PSg{P128, P147} & Shared definitions of turns-to-convergence and grounding cost in benchmark reports\\
R8 & Dialogic repair for the review side & mostly detection-oriented review mechanisms & Review bots that ask before acting on ambiguous comments\\
R9 & Longitudinal field studies of initiative dosing & \PSr{179} as the sole multi-day probe & Replicated boundary-timing effects across organisations\\
R10 & A theory-transfer programme: grounding and CA instruments for SE & 23 of 181 framed studies & Off-the-shelf coding schemes and measures reused across labs\\
\bottomrule
\end{tabular}
\end{table}

Two remarks qualify the table. The directions are ordered by the ratio of documented harm to invested effort, which is why the trust-cluster items lead. None requires new model capability, only interaction research, which places the agenda within reach of the SE and HCI communities that already own the corpus.

The table also carries an internal order of operations. R6 and R7 are enablers. Until simulated users travel with fidelity reports and process metrics have shared definitions, the measurement half of R1 through R5 stays bespoke to each laboratory, and results will not compose across papers. R2 and R3 are best pursued as a pair, because resistance and burden trade against each other. A stance that refuses to capitulate raises the human's checking load unless verification support prices that load back down. A sycophancy fix evaluated without burden measurement can win its benchmark and lose the workflow. R5 is the precondition for trustworthy agentic claims, since constraint tracking is what turns the thread and workflow rows of the evidence map from argument into measurement. The division of labour is equally legible in the corpus. The mining community already operates the shared corpora and is positioned to standardise telemetry definitions on infrastructure it owns \PSg{P52, P126, P128}. The HCI minority holds the observational instruments that R9 and R10 would scale \PSg{P147, P174}. The community that builds user simulators is the natural home of R6's fidelity-report norm \PSg{P94, P175}. Each direction is phrased so that failure is informative. A when-to-ask policy that cannot beat always-ask, or a stance that cannot hold under wrong pushback, would itself be a publishable boundary on the design space.

\subsection{Limitations of the Synthesis}\label{sec:disc:limits}

Beyond the methodological threats of Section~\ref{sec:threats}, three limits are specific to what this synthesis claims. First, the empty cells of the coverage map record an absence of evidence in this corpus, and that absence is no proof that no mechanism exists. A sparse cell such as sycophancy is an invitation to look, and possibly a signal that relevant work sits in an adjacent literature this review's boundary excluded. Second, the mechanism counts index research attention rather than maturity or effectiveness. A class with thirty-five studies is the best-populated, not the best-evidenced, and it is the evidence profile of Section~\ref{sec:rq5} that speaks to how well any mechanism works. Third, the framework is validated here by construction and by its coverage of 181 studies, together with the falsifiable predictions above. It is not yet validated by a predictive test on studies outside the corpus. That test is future work the replication package is designed to enable. The framework and taxonomies also inherit the corpus's skews toward chat-window loci, single-session protocols, and consumer-era assistants, so workflow-level and agentic claims rest on the thinnest row of the evidence map. The production-review unification rests on structural correspondence between the two failure catalogues rather than on any shared measurement the two literatures have jointly adopted. The shipped data allows every count, boundary, and code to be re-cut.

\section{Threats to Validity}\label{sec:threats}

\textbf{Construct validity.} The central construct, conversational interaction about code, has unstable terminology, and any query underrepresents some formulations. The protocol's answer was a master string plus three pre-registered contingency vocabulary families, to be executed only if a pre-defined twelve-seed recall check exposed misses in their territory. On the executed search the contingency did not trigger: six seeds entered through the master string across the databases, including the review-pragmatics seeds the third family was designed to protect. One seed was assessed and excluded on criteria, and five arXiv-only preprints, outside any database's index, were not admitted. The phenomena they study are covered in the corpus by peer-reviewed primaries. The seed-by-seed accounting and the unexecuted family strings ship with the package. The deliberate exclusion of \texttt{chat*} and \texttt{interactiv*} traded recall for precision. The snowballing outcome bears on the trade: of the nine additions, two carry exactly the excluded vocabulary in their titles (P175, interactive; P177, chat), and snowballing, not the string, is the channel that recovered them. What remains invisible is work using neither the master vocabulary nor citation links to the corpus, and the five arXiv-only seeds mark the boundary of the grey layer's reach.

\textbf{Internal validity.} Selection and coding are interpretive acts, and the protocol of Section~\ref{sec:method:reliability} distributes that interpretation instead of eliminating it. Authors calibrated on a duplicate-screened pilot batch (Cohen's $\kappa = 0.739$ before reconciliation). Following calibration, screening was divided between the two authors under the ordered exclusion protocol, and all 95 borderline records were adjudicated jointly at full text. Staged team audits re-opened every long not-primary exclusion and every EC1 exclusion. Extraction paired a lead extractor with second-author audits of the judgment-heavy fields. Every taxonomy definition was set in plenary, with previously coded studies re-checked on each change. Three residual risks remain and are worth stating plainly. Consensus decisions are not statistically independent, so the team's shared reading of a criterion can be systematically wrong in a way internal agreement will not reveal.
Beyond the calibration batch, no chance-corrected inter-rater agreement statistic is reported because screening was divided between the two authors. Consequently, differences in individual interpretations of the eligibility criteria may have affected study selection. The package supports independent re-screening and re-coding by other teams, which is the stronger check. Duplicate-decision propagation, which prevents cross-library divergence by construction, also removes cross-library agreement as an incidental consistency signal.

\textbf{External validity.} The corpus reflects a search in a field publishing at roughly seventy studies a year. The review's durable claims are the structures rather than the counts. The evidence skews toward standalone chat, one-session protocols, professional developers, and consumer-era assistants. The skew is itself reported as a finding, and the framework's agentic-invariance argument (Section~\ref{sec:framework:agentic}) is an argument, supported by the corpus's newest field evidence \PSg{P177, P179, P180}. It is not a demonstrated generalisation. English-language restriction and four-library coverage bound the population of studies.

\textbf{Conclusion validity.} Different analysts could cut T1 through T4 differently. The taxonomies claim usefulness and corpus coverage. They make no claim to uniqueness. The controls are published coding rules, per-code study membership lists, the plenary rule with re-checks on every definition change, and machine-readable data. Counts depend on coding granularity, and the coverage map's empty cells assert absence of evidence in this corpus, not impossibility. All 181 primary studies are peer reviewed, removing preprint-quality variance from the conclusions at the cost of excluding the newest unreviewed work.

\section{Conclusion}\label{sec:conclusion}

This review set out to treat the developer-model conversation as an object of study, and found a field that has become one. The 181 primary studies span under four years. They are rich in naturalistic dialogue data, thin in dialogue theory, and split into production and review literatures that describe one interpretive problem in isolation from each other. The synthesis gives that field working structure. An anatomy unpacks five senses of multi-turn interaction. A breakdown taxonomy organises fifteen failures into four macro-clusters. A mechanism catalogue and its coverage map expose four documented failures that almost nothing has been engineered against. An evidence profile locates the benchmark corner well below the sessions it makes claims about. The Common Ground Framework binds them into a reusable whole, with a diagnostic path from symptom to mechanism. The roadmap that falls out of the uncovered regions is deliberately buildable: when-to-ask economics, capitulation resistance, verification-burden measurement, constraint tracking, validated simulation, a conversational evaluation standard, and a theory-transfer programme. The replication package ships the full decision log, the codebook, the coded corpus, and the figure data.
In a field moving this fast, it lets the next iteration of this review be a diff rather than a restart. Conversation is becoming the durable interface between human intent and executable software. The framework offered here is a common ground for studying it, and the roadmap tells the field where that ground has yet to be broken.

\section*{Data Availability}
The replication package supporting this review is publicly available on Figshare at \url{https://figshare.com/s/e35b2f078cbdf7fa9a00}.
It contains the search strings as executed in each database, the inclusion and exclusion criteria, the per-record screening decisions for all retrieved records, the full-text assessment and exclusion log, the calibration batch with both raters' decisions, the seed-recall accounting, the codebook, the coded data-extraction sheet for the 181 primary studies, the taxonomy definitions, and figure data. 
The archive provides the information required to reproduce the study selection, to verify the reported classifications, and to inspect the data behind the taxonomies, the coverage map, and the analysis in this paper.

\section*{Declaration of generative AI and AI-assisted technologies\\ in the manuscript preparation process}
During the preparation of this work, the authors used AI-based tools (Grammarly, Claude, and ChatGPT) for language editing of author-written text (grammar, shortening, rewording), formatting of LaTeX tables, and checks. The search, screening, inclusion and exclusion decisions, data extraction, coding, classification, and conclusions are the authors' own. Authors read the full text of every primary study, and every statement this paper makes about a primary study was checked against that study.
All AI-edited text was reviewed and revised by the authors, who take full responsibility for the content of this article, following ARISMA guidelines \cite{moghaddam2026arisma}.

\section*{CRediT authorship contribution statement}
\textbf{Mahyar T. Moghaddam:} Conceptualization, Methodology, Investigation, Data curation, Formal analysis, Validation, Visualization, Writing -- original draft, Writing -- review \& editing.

\textbf{Torben Worm:} Conceptualization, Methodology, Investigation, Data curation, Formal analysis, Validation, Writing -- original draft, Writing -- review \& editing.

\section*{Declaration of competing interest}
The authors declare that they have no known competing financial interests or personal relationships that could have appeared to influence the work reported in this paper.

\section*{Funding}
This research did not receive any specific grant from funding agencies in the public, commercial, or not-for-profit sectors.

\bibliographystyle{elsarticle-num}
\bibliography{refs}

@techreport{kitchenham2007,
  title={Guidelines for Performing Systematic Literature Reviews in Software Engineering},
  author={Kitchenham, Barbara and Charters, Stuart},
  institution={Keele University and Durham University},
  type={EBSE Technical Report},
  number={EBSE-2007-01},
  year={2007}
}

@article{petersen2015,
  title={Guidelines for conducting systematic mapping studies in software engineering: An update},
  author={Petersen, Kai and Vakkalanka, Sairam and Kuzniarz, Ludwik},
  journal={Information and Software Technology},
  volume={64},
  pages={1--18},
  year={2015},
  doi={10.1016/j.infsof.2015.03.007}
}

@inproceedings{wohlin2014,
  title={Guidelines for snowballing in systematic literature studies and a replication in software engineering},
  author={Wohlin, Claes},
  booktitle={Proceedings of the 18th International Conference on Evaluation and Assessment in Software Engineering (EASE)},
  articleno={38},
  pages={1--10},
  year={2014},
  publisher={ACM},
  doi={10.1145/2601248.2601268}
}

@article{prisma2021,
  title={The {PRISMA} 2020 statement: An updated guideline for reporting systematic reviews},
  author={Page, Matthew J. and McKenzie, Joanne E. and Bossuyt, Patrick M. and Boutron, Isabelle and Hoffmann, Tammy C. and Mulrow, Cynthia D. and others},
  journal={BMJ},
  volume={372},
  pages={n71},
  year={2021},
  doi={10.1136/bmj.n71}
}

@article{prismas2021,
  title={{PRISMA-S}: An extension to the {PRISMA} statement for reporting literature searches in systematic reviews},
  author={Rethlefsen, Melissa L. and Kirtley, Shona and Waffenschmidt, Siw and Ayala, Ana Patricia and Moher, David and Page, Matthew J. and Koffel, Jonathan B.},
  journal={Systematic Reviews},
  volume={10},
  number={1},
  pages={39},
  year={2021},
  doi={10.1186/s13643-020-01542-z}
}

@incollection{clark1991,
  title={Grounding in communication},
  author={Clark, Herbert H. and Brennan, Susan E.},
  booktitle={Perspectives on Socially Shared Cognition},
  editor={Resnick, Lauren B. and Levine, John M. and Teasley, Stephanie D.},
  publisher={American Psychological Association},
  pages={127--149},
  year={1991},
  doi={10.1037/10096-006}
}

@book{clark1996,
  title={Using Language},
  author={Clark, Herbert H.},
  publisher={Cambridge University Press},
  year={1996},
  doi={10.1017/CBO9780511620539}
}

@article{schegloff1977,
  title={The preference for self-correction in the organization of repair in conversation},
  author={Schegloff, Emanuel A. and Jefferson, Gail and Sacks, Harvey},
  journal={Language},
  volume={53},
  number={2},
  pages={361--382},
  year={1977},
  doi={10.2307/413107}
}

@article{sacks1974,
  title={A simplest systematics for the organization of turn-taking for conversation},
  author={Sacks, Harvey and Schegloff, Emanuel A. and Jefferson, Gail},
  journal={Language},
  volume={50},
  number={4},
  pages={696--735},
  year={1974},
  doi={10.2307/412243}
}

@inproceedings{horvitz1999,
  title={Principles of mixed-initiative user interfaces},
  author={Horvitz, Eric},
  booktitle={Proceedings of the SIGCHI Conference on Human Factors in Computing Systems (CHI)},
  pages={159--166},
  year={1999},
  publisher={ACM},
  doi={10.1145/302979.303030}
}

@book{austin1962,
  title={How to Do Things with Words},
  author={Austin, John L.},
  publisher={Clarendon Press},
  address={Oxford},
  year={1962}
}

@incollection{grice1975,
  title={Logic and conversation},
  author={Grice, H. Paul},
  booktitle={Syntax and Semantics, Volume 3: Speech Acts},
  editor={Cole, Peter and Morgan, Jerry L.},
  publisher={Academic Press},
  pages={41--58},
  year={1975}
}

@incollection{traum2003,
  title={The information state approach to dialogue management},
  author={Traum, David R. and Larsson, Staffan},
  booktitle={Current and New Directions in Discourse and Dialogue},
  editor={van Kuppevelt, Jan and Smith, Ronnie W.},
  publisher={Springer},
  pages={325--353},
  year={2003},
  doi={10.1007/978-94-010-0019-2_15}
}

@misc{jurafsky2023,
  title={Speech and Language Processing},
  author={Jurafsky, Daniel and Martin, James H.},
  note={3rd edition draft},
  howpublished={\url{https://web.stanford.edu/~jurafsky/slp3/}},
  year={2023}
}

@article{sergeyuk2025,
  title={Human-{AI} experience in integrated development environments: A systematic literature review},
  author={Sergeyuk, Agnia and Zakharov, Ilya and Koshchenko, Ekaterina and Izadi, Maliheh},
  journal={Empirical Software Engineering},
  volume={31},
  number={3},
  pages={55},
  year={2026},
  doi={10.1007/s10664-025-10793-0}
}

@article{sapkota2025,
  title={Vibe coding vs. agentic coding: Fundamentals and practical implications of agentic {AI}},
  author={Sapkota, Ranjan and Roumeliotis, Konstantinos I. and Karkee, Manoj},
  journal={arXiv preprint arXiv:2505.19443},
  year={2025}
}

@article{gu2022,
  title={Recent advances in deep learning based dialogue systems: A systematic survey},
  author={Ni, Jinjie and Young, Tom and Pandelea, Vlad and Xue, Fuzhao and Cambria, Erik},
  journal={Artificial Intelligence Review},
  volume={56},
  number={4},
  pages={3055--3155},
  year={2023},
  doi={10.1007/s10462-022-10248-8}
}

@inproceedings{amershi2019,
  title={Guidelines for human-{AI} interaction},
  author={Amershi, Saleema and Weld, Dan and Vorvoreanu, Mihaela and Fourney, Adam and Nushi, Besmira and Collisson, Penny and Suh, Jina and Iqbal, Shamsi and Bennett, Paul N. and Inkpen, Kori and Teevan, Jaime and Kikin-Gil, Ruth and Horvitz, Eric},
  booktitle={Proceedings of the 2019 CHI Conference on Human Factors in Computing Systems},
  pages={1--13},
  year={2019},
  publisher={ACM},
  doi={10.1145/3290605.3300233}
}

@article{parasuraman1997,
  title={Humans and automation: Use, misuse, disuse, abuse},
  author={Parasuraman, Raja and Riley, Victor},
  journal={Human Factors},
  volume={39},
  number={2},
  pages={230--253},
  year={1997},
  doi={10.1518/001872097778543886}
}

@article{lee2004,
  title={Trust in automation: Designing for appropriate reliance},
  author={Lee, John D. and See, Katrina A.},
  journal={Human Factors},
  volume={46},
  number={1},
  pages={50--80},
  year={2004},
  doi={10.1518/hfes.46.1.50_30392}
}

@inproceedings{chi2016conv,
  title={Understanding conversational programmers: A perspective from the software industry},
  author={Chilana, Parmit K. and Singh, Rishabh and Guo, Philip J.},
  booktitle={Proceedings of the 2016 CHI Conference on Human Factors in Computing Systems},
  pages={1462--1472},
  year={2016},
  publisher={ACM},
  doi={10.1145/2858036.2858323}
}

@article{barke2023grounded,
  title={Grounded {Copilot}: How programmers interact with code-generating models},
  author={Barke, Shraddha and James, Michael B. and Polikarpova, Nadia},
  journal={Proceedings of the ACM on Programming Languages},
  volume={7},
  number={OOPSLA1},
  pages={85--111},
  year={2023},
  doi={10.1145/3586030}
}

@book{saldana2021,
  title={The Coding Manual for Qualitative Researchers},
  author={Salda{\~n}a, Johnny},
  publisher={SAGE},
  edition={4th},
  year={2021}
}

@article{hou2024,
  title={Large language models for software engineering: A systematic literature review},
  author={Hou, Xinyi and Zhao, Yanjie and Liu, Yue and Yang, Zhou and Wang, Kailong and Li, Li and Luo, Xiapu and Lo, David and Grundy, John and Wang, Haoyu},
  journal={ACM Transactions on Software Engineering and Methodology},
  volume={33},
  number={8},
  pages={1--79},
  year={2024},
  doi={10.1145/3695988}
}

@article{brooks1987,
  title={No silver bullet: Essence and accidents of software engineering},
  author={Brooks, Frederick P.},
  journal={Computer},
  volume={20},
  number={4},
  pages={10--19},
  year={1987},
  doi={10.1109/MC.1987.1663532}
}

@article{chen2021codex,
  title={Evaluating large language models trained on code},
  author={Chen, Mark and Tworek, Jerry and Jun, Heewoo and Yuan, Qiming and Pinto, Henrique Ponde de Oliveira and Kaplan, Jared and Edwards, Harri and Burda, Yuri and Joseph, Nicholas and Brockman, Greg and others},
  journal={arXiv preprint arXiv:2107.03374},
  year={2021}
}

@inproceedings{brown2020,
  title={Language models are few-shot learners},
  author={Brown, Tom B. and Mann, Benjamin and Ryder, Nick and Subbiah, Melanie and Kaplan, Jared and Dhariwal, Prafulla and Neelakantan, Arvind and Shyam, Pranav and Sastry, Girish and Askell, Amanda and others},
  booktitle={Advances in Neural Information Processing Systems 33 (NeurIPS)},
  pages={1877--1901},
  year={2020}
}

@article{bommasani2021,
  title={On the opportunities and risks of foundation models},
  author={Bommasani, Rishi and Hudson, Drew A. and Adeli, Ehsan and Altman, Russ and Arora, Simran and von Arx, Sydney and Bernstein, Michael S. and Bohg, Jeannette and Bosselut, Antoine and Brunskill, Emma and others},
  journal={arXiv preprint arXiv:2108.07258},
  year={2021}
}

@article{ziegler2024,
  title={Measuring {GitHub Copilot}'s impact on productivity},
  author={Ziegler, Albert and Kalliamvakou, Eirini and Li, X. Alice and Rice, Andrew and Rifkin, Devon and Simister, Shawn and Sittampalam, Ganesh and Aftandilian, Edward},
  journal={Communications of the ACM},
  volume={67},
  number={3},
  pages={54--63},
  year={2024},
  doi={10.1145/3633453}
}

@article{landis1977,
  title={The measurement of observer agreement for categorical data},
  author={Landis, J. Richard and Koch, Gary G.},
  journal={Biometrics},
  volume={33},
  number={1},
  pages={159--174},
  year={1977},
  doi={10.2307/2529310}
}

@article{moghaddam2026arisma,
  title={Arisma: Guidelines for ai-and llm-assisted systematic reviews, scoping reviews, and mapping studies},
  author={Moghaddam, Mahyar Tourchi and Alipour, Mina},
  journal={AGENTICS 2026. Springer.},
  year={2026}
}

\end{document}